%% file: main.tex
\documentclass{article} % For LaTeX2e
\usepackage{iclr2027_conference,times}

\input{math_commands.tex}

\input{preamble/pre}

\usepackage{hyperref}
\usepackage{url}
\usepackage{adjustbox}
\usepackage{multirow} 
\usepackage{booktabs}
\usepackage{graphicx}
\usepackage{subcaption}
\usepackage{amsmath,amssymb}
\usepackage{algorithm}
\usepackage{algpseudocode}
\usepackage{enumitem}
\usepackage{placeins}

\title{You Can't Read My Mind: Non-interactive \\
Secure Autoregressive LLM Inference}

\author{
\textbf{Jiahao Zhong}$^{1}$,
\textbf{Xiangning Wang}$^{1}$,
\textbf{Linru Zhang}$^{1}$,
\textbf{Yongsen Zheng}$^{1}$,
\textbf{Yujing Sun}$^{1}$, \\
\textbf{Ziyao Liu}$^{1}$,
\textbf{Huaxiong Wang}$^{1}$\thanks{Corresponding authors.},
\textbf{Kwok-Yan Lam}$^{1}$\footnotemark[1] \\[3pt]
$^{1}$Nanyang Technological University
}

\iclrfinalcopy % Uncomment for camera-ready version, but NOT for submission.
\begin{document}

\maketitle
% The abstract paragraph should be indented 1/2~inch (3~picas) on both left and
% right-hand margins. Use 10~point type, with a vertical spacing of 11~points.
% The word \textsc{Abstract} must be centered, in small caps, and in point size 12. Two
% line spaces precede the abstract. The abstract must be limited to one
% paragraph.

\begin{abstract}
Large Language Models (LLMs) excel at autoregressive generation but typically require server-side deployment, raising the risk of sensitive-data leakage. Fully Homomorphic Encryption (FHE) enables secure LLM inference directly over ciphertexts. However, autoregressive inference under FHE remains underexplored and faces challenges in both efficiency and generation quality. Token-by-token generation requires expensive vocabulary-wide operations, while approximate token selection over vocabulary introduces semantic errors and unintended mixtures of token embeddings. These operations recur at every decoding step, making their computational costs and approximation errors a bottleneck to a practical inference under FHE. To address these challenges, we propose \textbf{\method{}}, a non-interactive framework for secure autoregressive LLM inference. We introduce a novel inference flow: the server performs reasoning over ciphertexts, while a lightweight client model generates the answer locally with the returned reasoning latents. This design keeps vocabulary-dependent operations outside FHE evaluation. Fixed-length reasoning in encrypted latent space further reduces encrypted decoding from an average of 26.7 steps to 5 on GSM8K-Aug. To accelerate the decoding stage under FHE, we introduce a layout-compatible KV-cache decoding algorithm that efficiently reuses prefill KV-cache without packing-format conversion. We implement \method{} as an end-to-end system that achieves near-lossless generation quality and substantial efficiency gains. \method{} achieves an \textbf{85.91}$\boldsymbol{\times}$ per-step decoding speedup compared to MOAI. On a single H200 GPU, we report an amortized time of 49.9 seconds per query for decode stage and an end-to-end time of 14.8 minutes per query. \method{} is the first open-source system to support end-to-end, non-interactive autoregressive LLM inference under FHE.
\end{abstract}

\input{chapters/01introduction}
\input{chapters/02related_work}
\input{chapters/02preliminary}
\input{chapters/03latent}
\input{chapters/04fhe_eval}

\input{chapters/05experiments}

\input{chapters/06conclusion}

\subsection*{AI use statement}

% (This section is \textbf{required} and does not count toward the page limit.)

In this work, we used generative AI tools for debugging test function inputs, handling the extraction, storage, and loading of plaintext model weights, managing remote code repositories, and remotely monitoring the training process.
We have not used generative AI tools for core algorithm design or implementation.
Additionally, we used generative AI tools for sentence-level language polishing, but not to draft sections or generate large blocks of text. We have reviewed all AI-assisted work. All AI-assisted code was manually verified to ensure functional correctness. We take responsibility for the final content of this work,
including text, claims, code, and artifacts produced with the aid of generative AI.

% See the ICLR 2027 AI Policy for Authors for more details. This statement should
% not be more than 1 page.

% \subsection*{Ethics statement}

% (This section is \textbf{recommended} and does not count toward the page limit.)

% If authors feel that their paper submission raises questions regarding the Code
% of Ethics, they are encouraged to include a paragraph of Ethics Statement (at
% the end of the main text before references) to address potential concerns where
% appropriate. Topics include, but are not limited to, studies that involve human
% subjects, practices to data set releases, potentially harmful insights,
% methodologies and applications, potential conflicts of interest and sponsorship,
% discrimination/bias/fairness concerns, privacy and security issues, legal
% compliance, and research integrity issues (e.g., IRB, documentation, research
% ethics). This statement should not be more than 1 page.

\subsection*{Reproducibility statement}

% (This section is \textbf{recommended} and does not count toward the page limit.)

% It is important that the work published in ICLR is reproducible. Authors are
% strongly encouraged to include a paragraph-long Reproducibility Statement at the
% end of the main text (before references) to discuss the efforts that have been
% made to ensure reproducibility. This paragraph should not itself describe
% details needed for reproducing the results, but rather reference the parts of
% the main paper, appendix, and supplemental materials that will help with
% reproducibility. For example, for novel models or algorithms, a link to an
% anonymous downloadable source code can be submitted as supplementary materials;
% for theoretical results, clear explanations of any assumptions and a complete
% proof of the claims can be included in the appendix; for any datasets used in
% the experiments, a complete description of the data processing steps can be
% provided in the supplementary materials. Each of the above are examples of
% things that can be referenced in the reproducibility statement.

To ensure the reproducibility of our work, we have provided comprehensive details across the main text, appendix, and supplementary materials.
The core design of \method{}, including the FHE-friendly latent reasoning transfer and layout-compatible KV cache, is detailed in Section~\ref{sec:latent_transition} and Section~\ref{sec:online_softmax}.
Complete mathematical definitions and derivations for packing, vector--matrix muliplication, layout-compatible KV cache algorithm are provided in Appendix~\ref{app:packing_details} and Appendix~\ref{app:online_softmax}.
Hardware configurations, CKKS configurations, and implementation details are documented in Appendix~\ref{app:experiments}. 
To facilitate reproducibility, our anonymized source code is publicly available at \url{https://github.com/LWEpsilon-FHE/TELEX}.
% \subsubsection*{Author Contributions}
% If you'd like to, you may include  a section for author contributions as is done
% in many journals. This is optional and at the discretion of the authors.

% \subsubsection*{Acknowledgments}
% Use unnumbered third level headings for the acknowledgments. All
% acknowledgments, including those to funding agencies, go at the end of the paper.

\bibliography{reference}
\bibliographystyle{iclr2027_conference}

\appendix
\input{chapters/07appendix}

\end{document}

%% file: math_commands.tex
\usepackage{amsmath,amsfonts,bm}

\def\eqref#1{equation~\ref{#1}}
\def\1{\bm{1}}

\DeclareMathAlphabet{\mathsfit}{\encodingdefault}{\sfdefault}{m}{sl}
\SetMathAlphabet{\mathsfit}{bold}{\encodingdefault}{\sfdefault}{bx}{n}

%% file: preamble/pre.tex
\newcommand{\method}{\textsc{TELEX}}

\newcommand{\RR}{\mathbb{R}}
\newcommand{\CC}{\mathbb{C}}
\newcommand{\ZZ}{\mathbb{Z}}
\newcommand{\idx}[1]{[#1]}

\newcommand{\vct}[1]{\mathbf{#1}}
\newcommand{\trans}[1]{{#1}^{\top}}
\newcommand{\had}{\mathbin{\otimes}}
\newcommand{\colcat}{\mathbin{\|}}
\newcommand{\col}[2]{{#1}_{:,#2}}
\newcommand{\ct}[1]{ct_{\vct{#1}}}

\DeclareMathOperator{\Rot}{Rot}
\DeclareMathOperator{\Diag}{Diag}
\DeclareMathOperator{\Enc}{Enc}
\DeclareMathOperator{\Dec}{Dec}
\DeclareMathOperator{\Add}{Add}
\DeclareMathOperator{\Mult}{Mult}
\DeclareMathOperator{\PlainMult}{PlainMult}
\newcommand{\HERot}{\Rot^{\mathrm{HE}}}

\newcommand{\vocab}{\mathcal{V}}
\newcommand{\emb}{e_{\theta}}
\newcommand{\laststate}{H_{\theta}}
\newcommand{\lat}[1]{\vct{z}_{#1}}
\newcommand{\seqcat}{\mathbin{\oplus}}
\newcommand{\latentprob}{p_{\theta}}
\DeclareMathOperator{\Softmax}{softmax}
\newcommand{\eot}{\text{\texttt{<eot>}}}
\newcommand{\bottoken}{\text{\texttt{<bot>}}}

\newcommand{\EncCol}{\Enc_{\mathrm{col}}}
\newcommand{\EncRow}{\Enc_{\mathrm{row}}}
\newcommand{\Interleave}[1]{\mathcal{I}_{#1}}

\DeclareMathOperator{\Replicate}{Replicate}

\DeclareMathOperator{\Reduce}{Reduce}
\DeclareMathOperator{\ExpApprox}{Exp}
\DeclareMathOperator{\InvApprox}{Inv}
\DeclareMathOperator{\SiLU}{SiLU}

%% file: chapters/01introduction.tex
\section{Introduction}

Large Language Models (LLMs)~\citep{openai2024gpt4o,anthropic2024claude35sonnet,google2024gemini15} have rapidly advanced the state of the art across a wide range of generative tasks. These models commonly generate text autoregressively, predicting one token at a time conditioned on preceding tokens. Due to their substantial computational and memory requirements, LLMs are typically deployed on the server side, which easily lead to privacy information leakage ~\citep{lam2021ant,fan2023understanding}.

To address the privacy leakage concerns, Fully Homomorphic Encryption (FHE) has emerged as a promising cryptographic primitive for secure LLM inference, as it enables computation directly over encrypted data. However, its substantial computational overhead remains a major obstacle to practical deployment. Autoregressive LLM inference typically consists of two stages: prefill and decode. The prefill stage processes the entire input sequence, whereas the decode stage generates output token-by-token. Prior works have explored FHE-based systems on non-autoregressive models~\citep{moon2025thor,park2025powerformer,zimerman2023converting,zimerman2024power,rovida2024transformer,lim2025tricycle}, such as the BERT family, or on a prefill stage of an autoregressive model~\citep{zhang2026moai,de2025encryptedllm,yang2025arion,zhang2024secure}. Recent works extend inference to the decoding stage~\citep{park2026scalingfhebasedprivacypreservingml,yu2026cachemir,rosetta2026Yu}. Sylph~\citep{park2026scalingfhebasedprivacypreservingml} and Rossetta~\citep{rosetta2026Yu} reduce nonlinear-operation costs, while Cachemir~\citep{yu2026cachemir} results in suboptimal prefill efficiency. However, all of the above leave the vocabulary-dependent bottleneck unresolved.

Under autoregressive decoding, the output hidden state is projected onto the vocabulary, a token is discretely selected, and its ID directly indexes the embedding table for the next decoding step. However, neither discrete token selection nor indexing is naturally compatible with FHE. Under the CKKS~\citep{cheon2017homomorphic} scheme commonly
used in Transformer inference, 
nonlinear selection operations such as Argmax are
implemented via homomorphic polynomial approximations over
the entire vocabulary. The resulting approximation error makes it difficult to obtain an exact encrypted one-hot vector corresponding to a discrete token ID. Meanwhile, embedding retrieval cannot be performed via direct indexing and instead be typically realized as a dense vector-matrix multiplication over the full vocabulary embedding table.~\citep{kim2024privacy,avitan2025efficient}

This creates two fundamental challenges. 
First, large vocabularies in modern LLMs make vocabulary projection and embedding retrieval slow by incurring vocabulary-scale homomorphic computation.
Second, approximate token selection error corrupts generation quality by both selecting wrong token leading to semantically wrong answer, and input mixture of unrelated token embedding which results in unstable or collapsed generation~\citep{lim2026hyperion,lin2024critical,rho2025traveling,zhang2026soft}. 

 Appendix~\ref{app:nexus-boundary} demonstrates both failure modes of approximate token selection with the Argmax algorithm in NEXUS~\citep{zhang2024secure}. These vocabulary-dependent operations are repeated for every decoding step and therefore become a critical bottleneck for end-to-end secure autoregressive LLM inference. 

\begin{figure}
    \centering
    \includegraphics[width=1\linewidth]{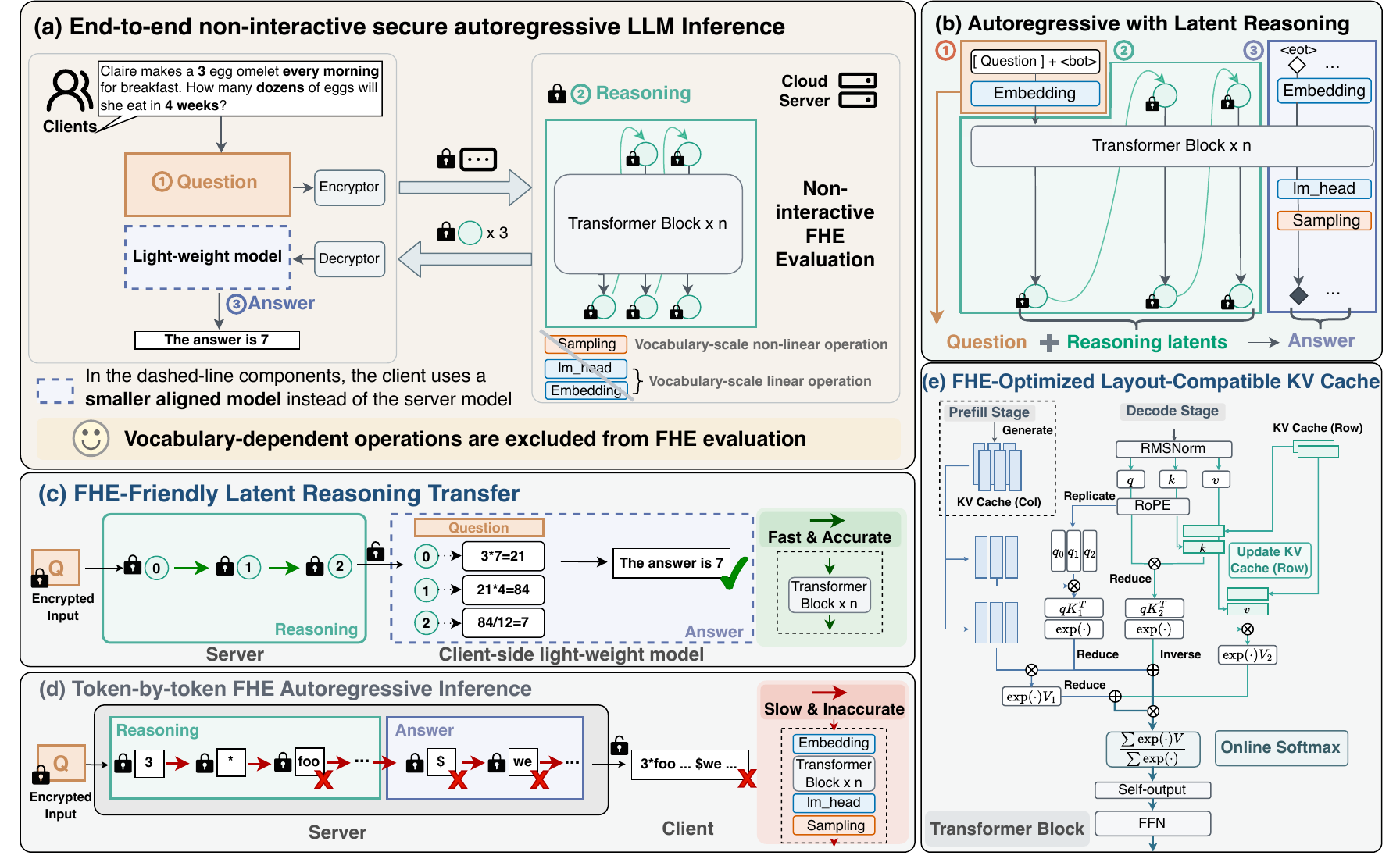}
    \caption{
    \textbf{Overview of \textsc{TELEX}.}
    (a) End-to-end non-interactive secure autoregressive LLM inference.
    (b) Latent reasoning decouples reasoning from token generation.
    (c) FHE-friendly latent reasoning transfer enables a lightweight client to generate answers from server reasoning latents, bypassing costly vocabulary-dependent FHE operations present in (d)'s token-by-token decoding approach.
    (e) Optimized Layout-compatible KV cache for efficient FHE decoding.
    }
    \label{fig:TELEX_framework}
\end{figure}

To address this challenge, we introduce \textbf{\method}, an FHE-based non-interactive secure autoregressive LLM inference framework. 
As shown in Figure~\ref{fig:TELEX_framework}(a), we delegate heavy and complex reasoning to server to compute under FHE. The encrypted reasoning latents are then returned to the client. The client uses a light-weight model to generate the answer with the decrypted reasoning latents. 

To achieve this, we propose an \textbf{FHE-friendly latent reasoning transfer} method in Figure~\ref{fig:TELEX_framework}(c), enabling a lightweight client model to recover the server's performance using the transferred reasoning latents. This design allows for non-interactive secure autoregressive inference, where the server performs multiple steps entirely within the encrypted latent space, removing vocabulary-dependent operations from the homomorphic critical path.

To further mitigate the computational bottleneck in the decode stage, we propose a \textbf{layout-compatible key--value (KV) cache} in Figure~\ref{fig:TELEX_framework}(e). This mechanism exploits the structure of online softmax to seamlessly combine MOAI's state-of-the-art column-packed KV cache with our row-packed representation, preserving prefill efficiency while enabling efficient KV cache decoding under FHE.

To the best of our knowledge, \method{} is the first open-source end-to-end system for non-interactive secure autoregressive LLM inference under FHE. The anonymized source code is available here\footnote{\url{https://github.com/LWEpsilon-FHE/TELEX}}.

In summary, our contributions are as follows:

\begin{itemize}[leftmargin=1.5em]
\item \textbf{Efficient non-inteactive secure autoregressive LLM inference.}
 By eliminating vocabulary-dependent operations from the FHE path and reducing encrypted decoding steps from 26.7 to 5, \method{} achieves a \textbf{21.9}$\sim$\textbf{22.7}$\boldsymbol{\times}$ decoding speedup while retaining at least 99\% of the server-side model's task performance under ciphertext inference.

\item \textbf{FHE-optimized layout-compatible KV cache.}
We propose an FHE-based KV-cache decoding method that preserves the optimized prefill efficiency without layout conversion. By efficiently utilizing the KV cache under FHE, \method{} delivers an \textbf{85.91}$\boldsymbol{\times}$ speedup over MOAI for a single decoding step.
\item \textbf{End-to-end CPU/GPU implementation.}
We implement \method{} end-to-end on both CPU and GPU platforms and evaluate the inference pipeline. 

On an H200 GPU running SIM-CoT-Llama-3.2-3B, we achieve an amortized decoding latency of \textbf{49.9 seconds per query} and an end-to-end latency of \textbf{14.8 minutes per query}, including prefill stage.

\end{itemize}

%% file: chapters/02related_work.tex
\subsection{Related Work}
\label{sec:related_work}

\paragraph{Secure Transformer and LLM Inference}
\label{sec:rw_fhe}
Existing secure Transformer and LLM inference generally follow either an interactive or a non-interactive paradigm. Interactive methods commonly employ MPC, optionally combined with HE, to reduce computation at the communication cost. Early works such as THE-X~\citep{chen2022x} demonstrated secure Transformer inference, followed by numerous protocol and model optimizations~\citep{hao2022iron,hou2026ciphergpt,liang2024merge,pang2024bolt,wu2024ditto,lu2023bumblebee,dong2023puma,jha2025entropy,zeng2025mpcache,zhang2025cipherprune,xu2025breaking}. However, such approaches can incur substantial communication overhead and require data owners to remain online~\citep{rhoencryption}.

These limitations motivate non-interactive inference based on FHE. Prior FHE-based Transformer methods primarily target non-autoregressive models or the prefill stage of autoregressive LLMs~\citep{moon2025thor,park2025powerformer,zimerman2023converting,zimerman2024power,rovida2024transformer,lim2025tricycle,zhang2026moai,zhang2024secure,de2025encryptedllm,yang2025arion}, with optimizations for ciphertext packing, homomorphic matrix operations, and non-linear evaluations.
% \linru{with optimizations for ciphertext packing, homomorphic matrix operations, and non-linear evaluations. }
Recent works extend FHE-based LLM inference to autoregressive decoding~\citep{park2026scalingfhebasedprivacypreservingml,yu2026cachemir}. Sylph~\citep{park2026scalingfhebasedprivacypreservingml} reduces non-linear evaluation costs through outlier mitigation, while ROSETTA~\citep{rosetta2026Yu} combines CKKS and TFHE for efficient non-linear evaluation. Cachemir~\citep{yu2026cachemir} trades off prefill efficiency for decoding optimization. However, vocabulary-dependent operations required at each decoding step remain largely unaddressed by these approaches. Modern LLMs typically operate over large vocabularies; for example, Llama-3.2 contains 128,256 tokens~\citep{meta2024llama32}. Consequently, vocabulary projection and embedding retrieval involve large vocabulary-wide linear operations, while encrypted token selection requires nonlinear approximation over the same vocabulary space. 
% \linru{describe why vocabulary-dependent decoding is the main bottleneck. Such as list the inference time or something}

\paragraph{Latent reasoning, continuous representations}
\label{sec:rw_latent}
Early work internalizes explicit reasoning through distillation~\citep{deng2023implicit} and progressive removal of reasoning tokens~\citep{deng2024explicit}. Other approaches explore looped computation~\citep{giannou2023looped,zhu2025scaling,jeddi2026loopformer}, auxiliary soft thoughts~\citep{xu2025softcot}, and autoregressive latent compression~\citep{tan2026think}. Some work explore autoregressive latent reasoning~\citep{xu2025softcot,tan2026think}. Coconut chains continuous hidden states as input embeddings, bypassing discrete token interface~\citep{hao2025coconut}. CODI advances this direction by trajectory-level distillation~\citep{shen2025codi}. SIM-CoT~\citep{wei2026sim} introduces step-level supervision and achieves accuracy comparable to supervised chain-of-thought (CoT) method on GSM8k-Aug~\citep{deng2024explicit} with Llama-3.2-1B.

%% file: chapters/02preliminary.tex
\section{Preliminary}
\paragraph{Notation.}
We write $\idx{n}=\{0,\ldots,n-1\}$ and use bold lowercase
letters for row vectors and uppercase letters for matrices.
For $\vct{v}\in\RR^n$, $\trans{\vct{v}}$ denotes its transpose.
The symbols $\had$ and $\colcat$ denote elementwise
multiplication and column concatenation, respectively.
For $k\in\ZZ$, cyclic rotation is defined by
$
\Rot_k(\vct{v})
=[v_{(i+k)\bmod n}]_{i\in\idx{n}}
$,
where positive and negative $k$ specify left and right rotations.
For $A=(a_{ij})\in\RR^{m\times d}$, $\col{A}{j}$ denotes
its $j$-th column. When $m=d$, its $k$-th cyclic diagonal is
$
\Diag_k(A)
=[a_{i,(i+k)\bmod m}]_{i\in\idx{m}}, k\in\idx{m}.
$

\subsection{Fully Homomorphic Encryption}
\label{sec:prelim_fhe}
We use CKKS~\citep{cheon2017homomorphic} to evaluate
approximate arithmetic on encrypted vectors. With polynomial
degree $N$, a power of two, CKKS provides $S=N/2$ complex
slots per ciphertext. Packing values into these slots
enables SIMD evaluation. Let $\ct{u}=\Enc(\vct{u})$ and $\ct{v}=\Enc(\vct{v})$
for $\vct{u},\vct{v}\in\CC^S$. The operation in CKKS scheme, with keys and encoding details omitted, are as follows:
\[
\begin{aligned}
\Dec(\Add(\ct{u},\ct{v})) = \vct{u}+\vct{v}&, \quad
\Dec(\Mult(\ct{u},\ct{v})) = \vct{u}\had\vct{v},\\
\Dec(\PlainMult(\ct{u},\vct{v})) = \vct{u}\had\vct{v}&, \quad 
\Dec(\HERot_k(\ct{u})) = \Rot_k(\vct{u}).
\end{aligned}
\]
Here, $\PlainMult$ uses an encoded plaintext operand. 
% and $\approx$ accounts for CKKS approximation error. 
At level $\ell$, the ciphertext modulus is
$Q_\ell=\prod_{i=0}^{\ell}q_i$, where the $q_i$ are distinct
primes. Fresh ciphertexts start at level $L$. Rescaling
controls the scale by reducing both the scale and modulus,
removing one prime per step. Bootstrapping refreshes
ciphertexts to support further computation~\citep{cheon2018bootstrapping}.

\subsection{Latent Reasoning}
\label{sec:prelim_latent}
Latent reasoning represents intermediate computation
as hidden states before generating an answer in
tokens.
For a prompt $x=(x_i)_{i\in\idx{T}}$, we append the
begin-of-thought token $\bottoken$ to enter the latent phase.
The initial prefix $U^{(0)}\in\RR^{(T+1)\times d}$ is
$
U^{(0)}
=[\emb(x_i)]_{i\in\idx{T}}\seqcat\emb(\bottoken)
$. Let $\emb:\vocab\to\RR^d$ embed tokens from vocabulary
$\vocab$, and let $\laststate(U)\in\RR^d$ return the
last-layer hidden state at the final position of a prefix $U$.
$K$ latent transitions are written as
$\lat{k} = \laststate(U^{(k)})$,
$U^{(k+1)} = U^{(k)}\seqcat\lat{k}$, $k\in\idx{K}$,
where $\seqcat$ appends a row along the sequence dimension.
Each latent state is fed back as the next input embedding.
After $K$ latent steps, the end-of-thought token $\eot$
is appended to form the answer prefix
$
U^{\mathrm{ans}}=U^{(K)}\seqcat\emb(\eot).
$
The model then generates answer tokens autoregressively:
$\vct{h}_t = \laststate(U^{\mathrm{ans}}\seqcat\emb(a_{<t})),\ 
\latentprob(a_t\mid U^{\mathrm{ans}},a_{<t}) = \Softmax(\vct{h}_t\trans{W_o})_{a_t}.$

%% file: chapters/03latent.tex
\section{Non-interactive Secure Autoregressive LLM Inference}

\label{sec:method}
We first introduce the problem setting and overview of TELEX, then describe our FHE-Friendly latent reasoning transfer method and the end-to-end inference protocol.
\subsection{Problem Setup and Framework Overview}
We consider a client holding a private question and a lightweight answer generator, and a server hosting a large latent-reasoning model obtained by post-training a pretrained LLM~\citep{hao2025coconut,shen2025codi,wei2026sim}.
As illustrated in Figure~\ref{fig:TELEX_framework}(b), latent-reasoning models recurrently feed hidden states back into the model without converting into tokens, instead using them as reasoning latents. \method{} exploits this structure to restrict server-side FHE evaluation to latent reasoning, while the client generates the answer using an aligned lightweight model, avoiding vocabulary-dependent operations under FHE. Since answer decoding in the original latent-reasoning model is conditioned on the latent trajectory, we align the client model to condition answer generation on the question and the returned latents, thereby recovering the performance of the server-side model.

During inference, the client encrypts locally computed question embeddings and sends them to the server, which evaluates a fixed number of steps under FHE non-interactively and returns the encrypted latents. The client decrypts the latents and generates the final answer with the aligned lightweight model.

\subsection{FHE-Friendly latent reasoning transfer}
\label{sec:latent_transition}
We present our methodology for latent reasoning transfer in Figure~\ref{fig:TELEX_framework}(c). First, we detail the cross-model bridging and dual-path training, which enable the client model to effectively consume server-side latents. Second, we design a dynamic selector that adaptively routes queries between step-by-step expansion and direct readout.
% \paragraph{Cross-model latent bridging.}
\paragraph{Learning to consume latent reasoning.}
To make server-side reasoning usable by the lightweight
client, we learn a mapping between their representation
spaces. Following the continuous communication interface
of Interlat~\citep{du2026enabling}, an adapter maps
the transmitted trajectory into a client-side soft prefix:
$
% \begin{equation}
    Z=[\lat{k}]_{k\in\idx{K}}\in\RR^{K\times d}, 
    % \qquad
    P=A_{\phi}(Z)\in\RR^{K\times d_c},
    % \label{eq:latent_prefix_adapter}
% \end{equation}
$
where $d_c$ is the client embedding dimension.
The prefix supplies reasoning context alongside the
question, yielding
\begin{equation}
    p_{\eta,\phi}(y\mid x,Z)
    =
    \prod_{t\in\idx{|y|}}
    p_{\eta}(y_t\mid x,P,y_{<t}),
    \label{eq:latent_conditional_generation}
\end{equation}
where $\eta$ and $\phi$ denote the client and adapter, respectively.

% \paragraph{Learning to consume latent reasoning.}
The client can consume the transmitted latent trajectory in two
ways: directly read out an answer, or first expand
the latents into explicit reasoning. Specifically,
Hidden-Prefix Transfer (HP) learns
$p_{\mathrm{HP}}(a\mid x,Z)$, whereas Latent-to-CoT
Transfer (L2C) yields an explicit reasoning chain $r$ and learns $p_{\mathrm{L2C}}(r,a\mid x,Z)$.
Explicit expansion provides a step-by-step route for
the client to use the reasoning latent, but also makes
the answer depend on its own intermediate generated tokens.
Consequently, errors introduced during expansion may accumulate and degrade answer accuracy. To mitigate this risk, we retain HP as a complementary direct readout path and adaptively selecting between the two routes for each question.
Given a reference CoT $r$ and answer $a$, the
branches receive target-specific supervision:
\begin{equation}
\begin{aligned}
    y^{\mathrm{HP}}=a,
    \qquad y^{\mathrm{L2C}}=(r,a),\quad
    \mathcal{L}_{\mathrm{CE}}^{(b)}
    =
    -\frac{1}{|y^{(b)}|}
    \log p_b(y^{(b)}\mid x,Z),
\end{aligned}
\label{eq:dual_decoding_supervision}
\end{equation}
where $b\in\{\mathrm{HP},\mathrm{L2C}\}$ and $p_b$
denotes the corresponding conditional model.

To encourage generation to benefit specifically from
the matched trajectory, L2C additionally learns to
prefer it over mismatched, zero, and absent latent
conditions. We consider three control conditions indexed by
$j\in\idx{3}$: mismatched latents ($j=0$),
zero latents ($j=1$), and removal of the latent
interface ($j=2$).
For the same reference sequence $y=(r,a)$, let $s_{+}$
denote its mean token log-probability under matched
latents, and $s_j$ the corresponding score under
the $j$-th control condition. We minimize 
    $\mathcal{L}_{\mathrm{pref},j}
    =
    -\log\sigma\!\left(
        \beta_{\mathrm{pref}}(s_{+}-s_j)
    \right),
    \label{eq:latent_preference_loss}$
where $\sigma$ is the sigmoid function and
$\beta_{\mathrm{pref}}>0$ controls preference strength.
A complementary separation loss encourages distinct
predictions under matched and mismatched trajectories 
$\mathcal{L}_{\mathrm{sep}}
    =
    [\mu_{\mathrm{sep}}-\overline{D}_{\mathrm{JS}}]_{+}
    \label{eq:latent_separation_loss}
$, 
where $[u]_{+}=\max(0,u)$ and
$\overline{D}_{\mathrm{JS}}$ is the Jensen--Shannon
divergence~\citep{lin1991divergence} between the two next-token distributions,
averaged over reference target positions.
The mismatched distribution is held fixed in this term.
The final L2C objective is
\begin{equation}
\begin{aligned}
    \mathcal{L}_{\mathrm{L2C}}
    &=
    \mathcal{L}_{\mathrm{CE}}^{(\mathrm{L2C})}
    +\lambda_{\mathrm{sep}}\mathcal{L}_{\mathrm{sep}}+
    \lambda_{\mathrm{pref}}
    \sum_{j\in\idx{3}}
        \mathcal{L}_{\mathrm{pref},j}.
\end{aligned}
\label{eq:l2c_training_objective}
\end{equation}
Task supervision rewards correct generation, separation
encourages sensitivity to latents, and preference
ties that sensitivity to the target response.
Similarly, HP is supervised on final answer only with mismatch/zero preferences and separation losses.

\paragraph{Dynamic selection for explicit expansion.}
Rather than always choosing the L2C
branch, the selector estimates whether explicit expansion
improves the answer over direct readout.
Let $\chi_{\mathrm{HP}},\chi_{\mathrm{L2C}}\in\{0,1\}$
indicate candidate correctness, and let $\vct{f}$
summarize the generated texts, confidence, and decoding
features. The conditional accuracy gain from choosing
L2C instead of HP is $\Delta(\vct{f}) =
\Pr(\chi_{\mathrm{L2C}}=1,\chi_{\mathrm{HP}}=0
        \mid\vct{f})-
    \Pr(\chi_{\mathrm{HP}}=1,\chi_{\mathrm{L2C}}=0
        \mid\vct{f}).$

A learned estimate $\Delta_{\psi}$ determines the
returned answer $\hat{a} =
\hat{a}_{\mathrm{L2C}}$ if $\Delta_{\psi}(\vct{f})>\tau$,
and $\hat{a}_{\mathrm{HP}}$ otherwise, 

where $\tau$ is calibrated on development data.
The selector thus balances the benefit of explicit
expansion against the reliability of direct latent
readout on each question.
\subsection{End-to-End Inference Protocol}
\label{sec:protocol}

After one-time CKKS key setup, the client retains the secret key and provides the public and evaluation keys to the server. Algorithm~\ref{alg:telex} summarizes the end-to-end protocol.
Here, $\mathcal{C}^{(k)}$ is the encrypted layer-wise KV cache after latent step $k$; $\mathsf{Prefill}$ initializes the cache, and $\mathsf{Decode}$ extends it while advancing the latent state. Tildes denote decrypted CKKS-approximate states. Notably, the online protocol executes in a single client--server round trip, achieving the desired non-interactive setting.

\begin{algorithm}[t]
\caption{TELEX End-to-end Inference given Private Question $x=(x_i)_{i\in\idx{T}}$, Latent Budget $K$. }
\label{alg:telex}
\centering
\fbox{%
\begin{minipage}[t]{0.45\linewidth}
\begin{algorithmic}[1]
% \Require Private question $x=(x_i)_{i\in\idx{T}}$;
         % latent budget $K$
\Statex \textbf{(1) Client:}
\State $U^{(0)} \gets
    [\emb(x_i)]_{i\in\idx{T}}\seqcat\emb(\bottoken)$
\State $\ct{U}^{(0)} \gets \Enc(U^{(0)})$
\State Send $\ct{U}^{(0)}$ to the server
\Statex
\Statex
\Statex \textbf{(4) Client after server computation:}
\State $\widetilde{\lat{k}} \gets \Dec(\ct{\lat{k}})$
       for $k\in\idx{K}$
\State Generate $a$ locally, conditioned on
       $x$ and $(\widetilde{\lat{k}})_{k\in\idx{K}}$

\Ensure Answer $a$
\end{algorithmic}
\end{minipage}%
}
\hfill
\fbox{%
\begin{minipage}[t]{0.45\linewidth}
\begin{algorithmic}[1]
% \Require $\ct{U}^{(0)}$

\Statex \textbf{(2) Server: encrypted prefill}
\State $\ct{U}^{(0)}$ from Client. 
\State $(\ct{\lat{0}}, \ct{\mathcal{C}}^{(0)}) \gets
    \mathsf{Eval}(\mathsf{Prefill}, \ct{U}^{(0)})$
\Statex
\Statex \textbf{(3) Server: latent decoding}
\For{$k=1,\ldots,K-1$}
    \State $\mathsf{Eval}(\mathsf{Decode},
        \ct{\lat{k-1}}, \ct{\mathcal{C}}^{(k-1)})$ 
    \State Store result as $(\ct{\lat{k}}, \ct{\mathcal{C}}^{(k)})$
\EndFor

\State Return $(\ct{\lat{k}})_{k\in\idx{K}}$ to the client
\end{algorithmic}
\end{minipage}%
}
\end{algorithm}
% \end{comment}

% 

%% file: chapters/04fhe_eval.tex
\section{Efficient FHE decoding with layout-compatible KV cache}
In this section, we first present the packing method and vector-matrix multiplication under ciphertext of \method{}. Then we introduce our layout-compatible KV cache method in Figure~\ref{fig:TELEX_framework}(e), followed by the details of non-linear function approximation.

\subsection{Packing Method and Vector--Matrix Multiplication}
\label{sec:packing_vmm}

\paragraph{Packing \& Interleaved batching.}
We retain column packing for the prefill KV cache~\citep{zhang2026moai,halevi2014algorithms} and use blockwise row packing for current-step vectors. Let $n$ denote the logical capacity per batch lane and $B=S/n$ the number of lanes. A hidden state of dimension $d$ is partitioned into feature blocks of length $n$, whereas a per-head vector of dimension $d_h\le n$ occupies one block.
Each ciphertext interleaves corresponding feature
blocks or cache columns across the $B$ examples. All ciphertexts use the same batch ordering and stride $B$. Rotations by multiples of $B$ rotate the logical coordinates within each lane without mixing examples~\citep{zhang2026moai,yang2025arion}. Formal definitions are provided in Appendix~\ref{app:packing_details}.

% \paragraph{Column-packed ct--ct multiplication.}
\paragraph{Vector--matrix multiplication}
We compute the query--key product directly from
the column-packed key cache using the full-replication
primitive of~\cite{halevi2014algorithms}.
Each query coordinate is replicated within its
batch lane and multiplied with the corresponding
encrypted key-cache column.
Summing these ciphertext--ciphertext (ct--ct)
products yields the query--key product without
transposing or repacking the cache.
The replication primitive and the column-packed
multiplication procedure are formalized in
Appendix~\ref{app:vmm_mult}.

% \textit{BSGS ct--pt multiplication.}
We evaluate linear projections using baby-step
giant-step (BSGS) ciphertext--plaintext (ct--pt)
multiplication on $n\times n$ plaintext weight
blocks~\citep{halevi2021bootstrapping}, preserving
the $(n,B)$ layout.
Baby-step rotations of each input block are
reused across diagonal groups and output blocks.
For each output block, contributions from all
input blocks are summed within each diagonal
group before its giant-step rotation; the
rotated sums are then added.
We select the split according to the input and
output ciphertext counts.
Pre-rotated cyclic diagonals are repeated across
lanes and encoded offline.
The algorithm and rotation-count analysis are provided in
Appendix~\ref{app:bsgs_correctness}.

\subsection{Layout-compatible KV cache for efficient FHE decoding}
\label{sec:online_softmax}

As shown in Figure~\ref{fig:TELEX_framework}(e), we handle the column-packed prefill cache and
row-packed decode KV through separate attention
paths, merging their unnormalized statistics
before normalization via online
softmax~\citep{dao2022flashattention,milakov2018online}.

\paragraph{Online softmax with shared slot geometry.}
We describe one attention head with dimension $d_h$ and
$m$ prefill positions, with positional transformations
already applied to queries and keys.
For each batch lane $r\in\idx{B}$, the query, keys,
and values are row vectors in $\RR^{d_h}$, and the
prefill-cache matrices satisfy $C_K^{(r)},C_V^{(r)}\in\RR^{m\times d_h}$.

For a single prefill-sequence block, the cache columns and per-head vectors use a shared capacity $n\ge\max(m,d_h)$, with $nB=S$.
They are padded to length $n$ along the sequence and feature axes when necessary.
Slot $tB+r$ represents sequence position $t$ in a
prefill-cache column and feature coordinate $t$
in a per-head row-packed vector.

% \paragraph{Online accumulation.}
Let $\mathcal{P}$ and $\mathcal{D}$
denote the disjoint sets of prefill and visible decode
positions. Omitting batch superscripts, define
$s_i=\vct{q}\trans{\vct{k}_i}/\sqrt{d_h}$.
For any subset $\mathcal{A}$ of visible positions, its
unnormalized attention statistics are
$\vct{u}_{\mathcal{A}}
= \sum_{i\in\mathcal{A}}
   \exp(s_i)\vct{v}_i,
\omega_{\mathcal{A}}
= \sum_{i\in\mathcal{A}}\exp(s_i)$.
These statistics are additive across disjoint subsets,
giving 
$\vct{o}
    =
    {
        (\vct{u}_{\mathcal{P}}+\vct{u}_{\mathcal{D}})
    }/{
        (\omega_{\mathcal{P}}+\omega_{\mathcal{D}})
    }.$

The accumulation is performed separately for each query;
only KV states, not query-dependent attention statistics,
persist across decoding steps.

\paragraph{Two compatible computation paths for KV cache.}
For the prefill-cache path, $\Replicate_{n,B}$ broadcasts
individual query coordinates for multiplication with
the corresponding key columns, leaving the original
row-packed query unchanged.
After exponentiation, each value-column reduction produces
one numerator coordinate, broadcast across all
$n$ logical positions within each batch lane.
Coordinate masks place these coordinates into their
corresponding row-packed feature positions, while
the denominator is broadcast within each batch lane.
For the decode-KV path, the query and each stored key
are multiplied directly in row packing. Feature reduction
produces a broadcast score whose exponential is aligned
with the row-packed value vector. Its weighted value and
weight therefore update the same numerator and denominator
accumulators without converting the decode KV pairs.
The details of layout-compatible KV cache via online softmax are in Appendix~\ref{app:online_softmax}.

\subsection{Non-linear Function Approximation}
\label{sec:nonlinear_approx}

We follow previous FHE implementations~\citep{zhang2026moai,zhang2024secure}
for the repeated-squaring exponential
$E(z)=(1+z/128)^{128}$ and geometric-series reciprocal
used in softmax. For RMSNorm, we adopt its
inverse-square-root routine, using affine initialization
followed by four Newton iterations and two Goldschmidt
refinement iterations
~\citep{goldschmidt1964applications,qu2022improvements}.

For SiLU, \cite{park2026scalingfhebasedprivacypreservingml} report a
degree-$31$ polynomial approximation and MOAI~\citep{zhang2026moai} uses a degree-$63$ polynomial approximation in their implementation. We retain the
exact linear component $x/2$ and approximate the even
remainder $\SiLU(x)-x/2$. Under this symmetry constraint,
degree bounds $31$ and $30$ define the same polynomial
family, since all odd-power coefficients above degree
one vanish. Our approximation therefore has degree at
most $30$. Its coefficients are fitted by weighted least
squares in a Chebyshev basis and an auxiliary uniform grid, then converted to the power basis for balanced-tree evaluation in 6 CKKS multiplicative levels.

%% file: chapters/05experiments.tex
\section{Experiments}
\label{sec:exp}

We evaluate three questions:
\textbf{RQ1:} Does transferring server latents improve
client-side reasoning?
\textbf{RQ2:} How much of the server's reasoning accuracy can the client recover under FHE?
\textbf{RQ3:} How do latent reasoning and KV caching improve end-to-end inference efficiency? Finally, we quantify the decoding speedups achieved through efficient KV cache utilization.

\paragraph{Models and datasets.}
 We use SIM-CoT-Llama-3.2-3B as the server and Llama-3.2-1B~\citep{meta2024llama32} as the client. We also evaluate Qwen3-0.6B~\citep{yang2025qwen3} as the client to demonstrate cross-model performance. Following SIM-CoT~\citep{wei2026sim}, we train and evaluate on GSM8K-Aug~\citep{deng2024explicit} as our in-domain dataset, which is an expanded version of GSM8K~\citep{cobbe2021training}. For out-of-domain (OOD) evaluation, we test on GSM-Hard~\citep{gao2023pal}, MultiArith~\citep{roy2015solving}, and SVAMP~\citep{patel2021nlp}. OOD Avg.\ is the unweighted mean across the three OOD benchmarks. The selector is fitted and calibrated on GSM8K-Aug splitdev and applied unchanged to OOD data.

\paragraph{Implementation.}
We use CKKS with $N=2^{16}$ and 128-bit security.
Our CPU implementation uses Microsoft SEAL~\citep{seal}
and FHE-MP-CNN~\citep{lee2022low} on an AMD EPYC 9755 128-Core Processor; our GPU implementation uses
PhantomFHE~\citep{DBLP:journals/tdsc/YangSDZLZ24} on a single NVIDIA H200. More CKKS parameters and details appear in
Appendix~\ref{app:exp_details}.

\subsection{Main Results}
\label{sec:exp_main}

\paragraph{Client-side gains from server latents (RQ1).}
Table~\ref{tab:plaintext_results} compares \method{} with 1B client baselines that receive no server latents. Here, No-CoT is supervised fine-tuning (SFT) on direct answers only, SFT-CoT is supervised fine-tuning on CoT-annotated data, SIM-CoT~\citep{wei2026sim} is a latent reasoning model. Conditioned on 6 latents from the 3B server, \method{} achieves 62.5\% on GSM8K-Aug, outperforming SFT-CoT and SIM-CoT by 4.1 and 6.4 percentage points, respectively. It also outperforms SFT-CoT and SIM-CoT on all three OOD benchmarks, with an OOD average of 61.6\%, compared with 56.8\% for SIM-CoT and 58.8\% for SFT-CoT.
These results demonstrate the benefit of server-to-client latent transfer over the compared client-only reasoning methods, including CoT post-training.
Oracle selection over the HP/L2C outputs reaches 67.6\% on GSM8K-Aug and 63.3\% OOD average, leaving 5.1 and 1.7 percentage points of selection headroom within the existing candidates.

\begin{table}
    \centering
    \footnotesize
    \caption{\textbf{Plaintext reasoning accuracy (\%) on in-domain and out-of-domain benchmarks.}
    All methods use a 1B client; \method{} receives 6 latent states from the 3B server. Its selector chooses between Hidden-Prefix (HP) and Latent-to-CoT (L2C) outputs.
    Oracle counts a prediction as correct whenever either branch produces the correct answer.}
    \label{tab:plaintext_results}
    \renewcommand{\arraystretch}{0.95}
    \begin{tabular}{lccccc}
        \toprule
        \multirow{2}{*}{Method}
        & In-Domain
        & \multicolumn{4}{c}{Out-of-Domain} \\
        \cmidrule(lr){2-2}
        \cmidrule(lr){3-6}
        & GSM8K-Aug & GSM-Hard & MultiArith & SVAMP & OOD Avg. \\
        \midrule
        No CoT  & 28.8 & 6.3 & 50.3 & 26.7 & 27.8 \\
        SFT-CoT & 58.4 & 13.9 & 96.7 & 65.7 & 58.8 \\
        SIM-CoT & 56.1 & 12.7 & 96.2 & 61.5 & 56.8 \\
        \textbf{\method}
        & \textbf{62.5} & \textbf{16.3} & \textbf{98.9} & \textbf{69.7} & \textbf{61.6} \\
        \midrule
        \method (Oracle)
        & 67.6 & 17.5 & 99.4 & 73.0 & 63.3  \\
        \bottomrule
    \end{tabular}
\end{table}

\setlength{\floatsep}{6pt}
\begin{table}
\centering
\footnotesize
\caption{\textbf{Recovery of server reasoning accuracy (\%).}
Recovery rate measures the average of GSM8K-Aug and OOD Avg.\ accuracies relative to the server model.}
\label{tab:reasoning_accuracy}
\renewcommand{\arraystretch}{0.95}
\begin{tabular}{@{}lccc@{}}
\toprule
Method                       & \multicolumn{1}{l}{GSM8K-Aug} & \multicolumn{1}{l}{OOD Avg.} & \multicolumn{1}{l}{Recovery rate} \\ \midrule
\textit{Server: SIM-CoT-Llama-3.2-3B} & 62.1                          & 63.2                         & 100\%                             \\ \midrule
\textit{Client: Llama-3.2-1B}  & & &                                                                             \\
TELEX under Plaintext        & 62.5                          & 61.6                         & 99.0\%                            \\
TELEX under FHE              & 62.5                          & 61.5                         & 99.0\%                            \\ \midrule
\textit{Client: Qwen3-0.6B}                                                                                       \\
TELEX under Plaintext        & 61.7                          & 67.4                         & 103.0\%                           \\
TELEX under FHE              & 61.7                          & 67.2                         & 102.9\%                           \\ \bottomrule
\end{tabular}
\end{table}

\paragraph{Recovering server reasoning accuracy (RQ2).}
Table~\ref{tab:reasoning_accuracy} evaluates whether \method{} preserves the server's reasoning capability when answer generation is carried out by smaller clients under FHE. With Llama-3.2-1B, \method{} retains 99.0\% of the 3B server's average accuracy, while Qwen3-0.6B achieves a 102.9\% recovery rate. Notably, the encrypted pipeline closely matches its plaintext counterpart, with no degradation on GSM8K-Aug while OOD. Avg.\ decreases by only 0.1 and 0.2
percentage points for Llama-3.2-1B and Qwen3-0.6B,
respectively. These results show that \method{} effectively preserves server-level reasoning accuracy even when the transferred latent reasoning while moving answer generation to a smaller client.
Appendix~\ref{app:cross_model_result} extends \method{} to additional latent reasoning methods, demonstrating its generality across heterogeneous server--client settings. The error analysis in Appendix~\ref{app:exp_error} (Figure~\ref{fig:error_trends}) confirms stable multi-step latent reasoning under FHE. Specifically, errors remain zero-centered and narrow after step 3 without growing monotonically. Together with the retained task accuracy, these results validate our system's robustness.

\paragraph{End-to-end efficiency (RQ3).}
Table~\ref{tab:efficiency_ablation} quantifies the contributions of latent reasoning and KV caching. 
\method{} uses 6 latents using 5 decoding steps after prefill and requires 49.9\,s for decode stage
and 14.8\,min per query, including prefill stage. Without latent reasoning, the reasoning sequence grows to 27.7 tokens, corresponding to an average of 26.7 decoding steps, and decoding time increases by $21.9$--$22.7\times$; without KV caching, decoding time increases by $85.9\times$. Removing both raises query time to 429.0--446.4\,min, yielding a $29.0$--$30.2\times$ end-to-end speedup for
\method{}. These gains combine a shorter reasoning trajectory with reuse of encrypted KV cache. 

% origin layout
\begin{table}[t]
\centering
\footnotesize
\caption{\textbf{Efficiency ablations of \method.} The variants disable latent   reasoning, KV caching, or both. \# Tokens/Latents reports the total reasoning sequence
length, including the first token/latent produced during prefill. Query time includes prefill stage.}
\label{tab:efficiency_ablation}
\renewcommand{\arraystretch}{0.95}
\begin{tabular}{lccc}
\toprule
Method & \# Tokens/Latents & Decoding Time (s) & Query Time (min) \\
\midrule
TELEX & 6 & 49.9 & 14.8 \\
w/o Latent & 27.7 & 1092.6--1134.5 & 32.6--32.9 \\
w/o KV Cache & 6 & 4288.5 & 85.4 \\
% w/o KV Cache and Latent & 27.7 & 24901.2--25739.3 & 7.150--7.440 \\
w/o Both & 27.7 & 24901.2--25739.3 & 429.0--446.4 \\
\bottomrule
\end{tabular}
\end{table}

\paragraph{Sources of decoding speedup.}
Table~\ref{tab:telex-moai-step1} compares \method{} with
MOAI~\citep{zhang2026moai} for the first decoding step of
the 28-layer Llama-3.2-3B.
\method{} reduces amortized computation from 844.61 to
9.83\,s/input, an $85.91\times$ speedup.
KV reuse avoids recomputing prefix representations,
while compact current-token packing reduces ciphertext
processing in projections and bootstrapping.
Beyond the first step, Figure~\ref{fig:attention_timing}
in Appendix~\ref{app:exp_runtime} shows that per-step
decoding time grows linearly with the step length,
increasing from 9.83 to 10.12\,s over five steps.
The single-layer breakdown in
Appendix~\ref{sec:layer_runtime_breakdown}
(Table~\ref{tab:layer_breakdown}) further details the
operation costs and ciphertext-level schedule.

% \begin{comment}
\begin{table}[t]
  \centering
  \footnotesize
  \caption{Amortized time for the first decoding step
  of the Llama-3.2-3B transformer.
  Speedups are computed from unrounded times.}
  \label{tab:telex-moai-step1}
  \renewcommand{\arraystretch}{0.95}
  \begin{tabular}{@{}lrrr@{}}
    \toprule
    Operation & MOAI (s/input) & TELEX (s/input) & Speedup ($\times$) \\
    \midrule
    Input RMSNorm
        & 0.35   & 0.01 & 41.3 \\
    Q/K/V projection + RoPE
        & 76.40  & 0.80 & 95.7 \\
    Attention ($QK^\top$ + Softmax + $AV$)
        & 105.13 & 3.98 & 26.4 \\
    Attention output projection
        & 9.74   & 0.15 & 65.0 \\
    Post-attention RMSNorm
        & 0.35   & 0.01 & 44.9 \\
    Gate/up projection
        & 200.83 & 1.26 & 159.4 \\
    SiLU + elementwise product
        & 52.57  & 0.05 & 1163.6 \\
    Down projection + residual
        & 25.87  & 0.39 & 67.2 \\
    Bootstrapping
        & 373.35 & 3.20 & 116.9 \\
    \midrule
    \textbf{Total}
        & \textbf{844.61}
        & \textbf{9.83}
        & \textbf{85.91} \\
    \bottomrule
  \end{tabular}
\end{table}
% \end{comment}

%% file: chapters/06conclusion.tex
\section{Conclusion}
We introduce \method, an end-to-end framework for non-interactive secure autoregressive LLM inference. Through a novel FHE-friendly latent reasoning transfer, we successfully eliminate vocabulary-dependent operations from the FHE critical path. To further accelerate the decode stage, we develop a layout-compatible KV cache that preserves prefill efficiency without costly packing-format conversions. \method{} achieves near-lossless generation quality and substantially outperforms the state-of-the-art HE-based Transformer inference work~\citep{zhang2026moai} in decoding efficiency. It reduces amortized decoding time to under 1 minute per query and end-to-end inference in about 15 minutes on a single H200 GPU.

\section*{Acknowledgments}
\noindent This research is supported by the National Research Foundation, Singapore and Infocomm Media Development Authority under its Trust Tech Funding Initiative. Any opinions, findings and conclusions or recommendations expressed in this material are those of the author(s) and do not reflect the views of National Research Foundation, Singapore and Infocomm Media Development Authority.

%% file: chapters/07appendix.tex
\section{Failure Modes of Approximate Token Selection: Token Errors and Embedding Divergence}
\label{app:nexus-boundary}

We evaluate the released NEXUS~\citep{zhang2024secure} Argmax on Llama-3.2-1B using 512 documents from the C4 validation set~\citep{raffel2020exploring}, with one 128-token prefix per document and plaintext top-4096 candidate sets.

\begin{figure}[htbp]
\centering
\includegraphics[width=0.6\linewidth]{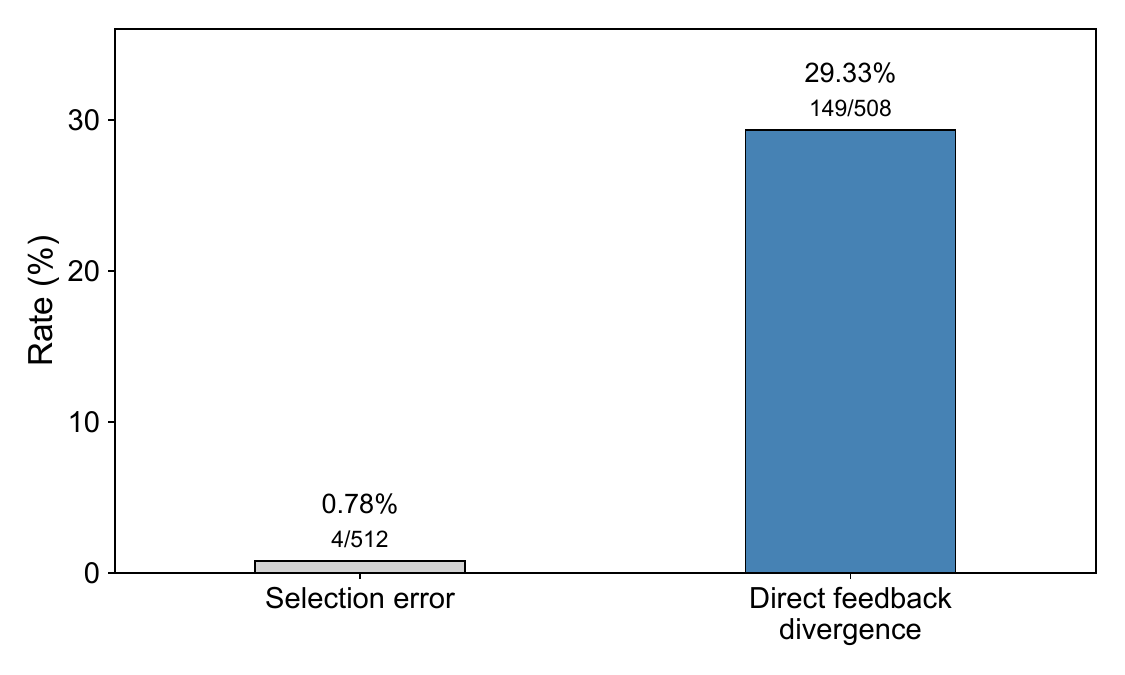}
\caption{\textbf{Failure modes of approximate token selection.} \textit{Selection error} is measured over all 512 test cases. \textit{Direct-feedback divergence} isolates the 508 cases with a correct hard selection, measuring the frequency at which feeding back the approximated embedding—rather than the exact winner embedding—causes the model to predict a different greedy token at the next generation step.}
\label{fig:nexus-divergence}
\end{figure}

As shown in Figure~\ref{fig:nexus-divergence}, NEXUS changes the
hard-selected token in only 4 of 512 cases (0.78\%). However, the correct token attaining the maximum value does not guarantee the correctness of the FHE-approximated embedding fed into the next autoregressive step. Among the 508 cases with a correct hard selection, directly feeding back$\widetilde{\mathbf e}= \mathbf b^\top \mathbf E_C$,
where $\mathbf b$ is the decrypted approximate selection vector and
$\mathbf E_C$ contains the candidate embeddings, changes the subsequent
greedy token in 149 cases (29.33\%) relative to using the exact
winner embedding.

This discrepancy exposes a distinct failure mode of approximate
selection under FHE. An approximate Argmax may assign its maximum value to the correct token's position, while still producing a selector $\mathbf b$ that deviates from an exact one-hot vector. Thus, residual approximation error in the selector is converted directly into a mixture of random embeddings.

This effect is particularly relevant to encrypted autoregressive
generation because embedding retrieval is naturally implemented as a
linear transformation of the encrypted selection vector. Unlike a
plaintext table lookup, which returns exactly one embedding row, the
linear encrypted lookup preserves residual nonzero coefficients in
$\mathbf b$ and therefore propagates them into the recovered embedding.
Consequently, approximate selection errors corrupt generation quality in two distinct ways. While large errors alter the hard token decision and lead to semantically wrong answers, the minor errors results in mixture of unrelated token embeddings representation passed to the next decoding step, which destabilizes subsequent hidden states and ultimately results in unstable or collapsed generation.

The 29.33\% next-token divergence observed here therefore indicates that
hard-selection accuracy alone can substantially underestimate the effect
of approximate token selection on end-to-end autoregressive generation.

\section{Details of Packing and Interleaved Batching.}
\label{app:packing_details}

This appendix formalizes the packing layouts and
interleaved batching introduced in
Section~\ref{sec:packing_vmm}.
We use $S=N/2$ CKKS slots,
with $\idx{q}=\{0,\ldots,q-1\}$.
For a plaintext vector, $\Rot_k$ denotes a cyclic
left rotation by $k$ positions over its logical
length; $\HERot_k$ denotes the corresponding
homomorphic rotation over the $S$ ciphertext slots.
The algebraic identities below describe ideal
slotwise arithmetic, while decrypted CKKS outputs
satisfy the corresponding relations approximately.

\paragraph{Column and row packing.}
We use column packing for matrix blocks and row
packing for individual
vectors~\citep{zhang2026moai,halevi2014algorithms}.
For a matrix block $X\in\RR^{m\times p}$ with
$m\le S$, column packing encrypts each column
separately:
\begin{equation}
    \EncCol(X)
    =
    \left(
        \Enc\!\left(
            \trans{\col{X}{j}}
            \colcat\vct{0}_{S-m}
        \right)
    \right)_{j\in\idx{p}},
    \label{eq:column_packing}
\end{equation}
where $\vct{0}_q$ denotes an all-zero vector of length $q$.
For a row vector $\vct{x}\in\RR^p$ with $p\le S$,
row packing places its elements in a
single ciphertext:
\begin{equation}
    \EncRow(\vct{x})
    =
    \Enc\!\left(
        \vct{x}\colcat\vct{0}_{S-p}
    \right).
    \label{eq:row_packing}
\end{equation}

\paragraph{Interleaved batching.}
Following~\cite{zhang2026moai}, we interleave
multiple logical vectors to utilize the available
slots. Let $n$ be a divisor of $S$ denoting the padded logical capacity per batch lane, and let $B=S/n$.
For $\vct{x}^{(r)}\in\RR^n$, $r\in\idx{B}$,
define
\begin{equation}
\begin{aligned}
    \vct{x}_{\mathrm{I}}
    &=
    \Interleave{B}\!\left(
        (\vct{x}^{(r)})_{r\in\idx{B}}
    \right)\in\RR^S,\\
    (\vct{x}_{\mathrm{I}})_{tB+r}
    &=x_t^{(r)},
    \qquad t\in\idx{n},\ r\in\idx{B}.
\end{aligned}
\label{eq:interleaved_row}
\end{equation}
The resulting ciphertext is
$\ct{x_{\mathrm{I}}}=\Enc(\vct{x}_{\mathrm{I}})$, where unused lanes are padded with zeros.

For any $k\in\ZZ$, this layout satisfies
\begin{equation}
    \left(
        \Rot_{kB}(\vct{x}_{\mathrm{I}})
    \right)_{tB+r}
    =
    x_{(t+k)\bmod n}^{(r)}.
    \label{eq:interleaved_rotation}
\end{equation}
Indeed, adding $kB$ to a slot index changes its
logical coordinate but preserves its residue
modulo $B$. Thus, $\HERot_{kB}$ rotates every
logical vector by $k$ positions without mixing
batch lanes.

The capacity $n$ is a packing-block parameter and is distinct from the model hidden dimension $d$. All projection blocks and attention operands use the same batch ordering and stride $B$. In our configuration,
\[
    m=d_h=n=128,\qquad
    d=3072,\qquad
    B=256,\qquad
    S=nB=32768.
\]
Thus, a batched hidden state is represented by $24$ interleaved row-packed ciphertexts, while a batched per-head vector occupies one ciphertext.

\section{Details of Replication primitive and Column-packed ct–ct Multiplication.}
\label{app:vmm_mult}
This appendix formalizes the replication primitive and
Column-packed ct--ct multiplication introduced in
Section~\ref{sec:packing_vmm}.

\paragraph{Replication.}
We use the full-replication primitive
of~\cite{halevi2014algorithms}.
For $\vct{v}\in\RR^p$, $p\le S$, and
$\ct{v}=\EncRow(\vct{v})$, define
\begin{equation}
\begin{aligned}
    (\ct{r_i})_{i\in\idx{p}}
    &\gets \Replicate_p(\ct{v}),\\
    \Dec(\ct{r_i})
    &\approx v_i\vct{1}_S,
    \qquad i\in\idx{p},
\end{aligned}
\label{eq:replicate}
\end{equation}
where $\vct{1}_S$ is the all-one row vector of
length $S$. Each output therefore broadcasts one
input coordinate across all ciphertext slots.

For interleaved input
\[
    \vct{v}_{\mathrm{I}}
    =
    \Interleave{B}\!\left(
        (\vct{v}^{(r)})_{r\in\idx{B}}
    \right),
    \qquad \vct{v}^{(r)}\in\RR^n,\quad nB=S,
\]
let $\ct{v_{\mathrm{I}}}=\Enc(\vct{v}_{\mathrm{I}})$.
The lane-wise variant is defined by
\begin{equation}
\begin{aligned}
    (\ct{r_i})_{i\in\idx{n}}
    &\gets
    \Replicate_{n,B}(\ct{v_{\mathrm{I}}}),\\
    \left(\Dec(\ct{r_i})\right)_{tB+r}
    &\approx v_i^{(r)},
\end{aligned}
\label{eq:interleaved_replicate}
\end{equation}
for $i,t\in\idx{n}$ and $r\in\idx{B}$.
This variant applies the logical replication
operations independently to every lane, using
lane-repeated masks and rotations by multiples
of $B$. Consequently, each output broadcasts one
coordinate within every lane without mixing
different vectors.

\paragraph{Column-packed ct--ct multiplication.}
Let $C\in\RR^{m\times p}$ with $m,p\le S$ and
$\EncCol(C)=(\ct{c_i})_{i\in\idx{p}}$.
For $\vct{v}\in\RR^p$, multiplication by the
transposed matrix satisfies
\begin{equation}
    \vct{v}\trans{C}
    =
    \sum_{i\in\idx{p}}
        v_i\trans{\col{C}{i}}.
    \label{eq:transposed_vmm}
\end{equation}
Given $\ct{v}=\EncRow(\vct{v})$, we evaluate this
product as
\begin{equation}
\begin{aligned}
    (\ct{r_i})_{i\in\idx{p}}
    &\gets \Replicate_p(\ct{v}),\\
    \ct{y}
    &\gets
    \sum_{i\in\idx{p}}
        \Mult(\ct{r_i},\ct{c_i}).
\end{aligned}
\label{eq:replicate_vmm}
\end{equation}
Here, $\Mult$ denotes slotwise ciphertext--ciphertext
multiplication. By Equation~\ref{eq:replicate},
the $i$-th product encrypts the $i$-th column of
$C$, scaled by $v_i$, with zero padding in the
remaining slots. Therefore,
\begin{equation}
    \Dec(\ct{y})
    \approx
    (\vct{v}\trans{C})
    \colcat\vct{0}_{S-m}.
    \label{eq:replicate_vmm_output}
\end{equation}
This directly supports the query--key product
$\vct{q}\trans{C_K}$ for a column-packed key
cache $C_K$.

For the single-head query--key product, we instantiate
$p=d_h$ and $C=C_K\in\RR^{m\times d_h}$.
In our configuration, $m=p=d_h=n=128$.

\paragraph{Interleaved extension.}
The same computation applies to batched vectors
and cache matrices when their lane layouts are
aligned. Specifically, choose a common logical
length $n$ satisfying $n\mid S$ and $m,p\le n$,
and set $B=S/n$.
For each lane $r\in\idx{B}$, let
$\vct{v}^{(r)}\in\RR^p$ and
$C^{(r)}\in\RR^{m\times p}$.

Pad each input vector and each matrix column to
length $n$, then interleave them using the same
lane ordering. Let $\ct{v_{\mathrm{I}}}$ denote
the encrypted interleaved input and
$\ct{c_{i,\mathrm{I}}}$ the encrypted interleaving
of the padded $i$-th columns. We compute
\begin{equation}
\begin{aligned}
    (\ct{r_i})_{i\in\idx{n}}
    &\gets
    \Replicate_{n,B}(\ct{v_{\mathrm{I}}}),\\
    \ct{y_{\mathrm{I}}}
    &\gets
    \sum_{i\in\idx{p}}
        \Mult(\ct{r_i},\ct{c_{i,\mathrm{I}}}).
\end{aligned}
\label{eq:interleaved_ctct_vmm}
\end{equation}
Only the replicated outputs indexed by
$i\in\idx{p}$ are needed. For $t\in\idx{n}$
and $r\in\idx{B}$, the result satisfies
\begin{equation}
    \left(
        \Dec(\ct{y_{\mathrm{I}}})
    \right)_{tB+r}
    \approx
    \begin{cases}
        \left(
            \vct{v}^{(r)}\trans{C^{(r)}}
        \right)_t,
        & 0\le t<m,\\
        0,
        & m\le t<n.
    \end{cases}
    \label{eq:interleaved_ctct_output}
\end{equation}
Thus, each lane independently computes its vector--matrix product.

\section{Algorithm of Interleaved BSGS Multiplication}
\label{app:bsgs_correctness}

\begin{algorithm}[t]
\caption{BSGS ct--pt vector--matrix multiplication}
\label{alg:bsgs_vmm}
\begin{algorithmic}[1]
\Require $\ct{x_{\mathrm{I}}}$;
         plaintexts $\vct{p}_{j,i}$;
         $bg=n$, $nB=S$
\Ensure $\ct{y_{\mathrm{I}}}$ encrypting the interleaved
        products $(\vct{x}^{(r)}W)_{r\in\idx{B}}$

\Statex \textbf{Baby steps:}
\State $\ct{u_0} \gets \ct{x_{\mathrm{I}}}$
\For{$i=1,\ldots,b-1$}
    \State $\ct{u_i} \gets
        \HERot_{iB}(\ct{x_{\mathrm{I}}})$
\EndFor

\Statex \textbf{Group accumulation:}
\For{$j=0,\ldots,g-1$}
    \State $\ct{t_j} \gets
        \PlainMult(\ct{u_0},\vct{p}_{j,0})$
    \For{$i=1,\ldots,b-1$}
        \State $\ct{t_j} \gets
            \Add\!\left(
                \ct{t_j},
                \PlainMult(\ct{u_i},\vct{p}_{j,i})
            \right)$
    \EndFor
\EndFor

\Statex \textbf{Giant steps:}
\State $\ct{y_{\mathrm{I}}} \gets \ct{t_0}$
\For{$j=1,\ldots,g-1$}
    \State $\ct{y_{\mathrm{I}}} \gets
        \Add\!\left(
            \ct{y_{\mathrm{I}}},
            \HERot_{jbB}(\ct{t_j})
        \right)$
\EndFor
\State \Return $\ct{y_{\mathrm{I}}}$
\end{algorithmic}
\end{algorithm}

We describe multiplication by one plaintext weight
block $W\in\RR^{n\times n}$.
For each batch lane $r\in\idx{B}$, let
$\vct{x}^{(r)}\in\RR^n$ be the corresponding input
feature block, where $nB=S$.
Choose positive integers $b$ and $g$ such that $bg=n$.

For $k\in\idx{n}$, define
\[
    \vct{d}_k=\Diag_k(\trans{W}),
    \qquad
    (\vct{d}_k)_t=w_{(t+k)\bmod n,t}.
\]
For $j\in\idx{g}$ and $i\in\idx{b}$, define the
plaintext slot vector $\vct{p}_{j,i}\in\RR^S$ by
\[
    (\vct{p}_{j,i})_{tB+r}
    =
    \left(
        \Rot_{-jb}(\vct{d}_{jb+i})
    \right)_t,
    \qquad t\in\idx{n},\ r\in\idx{B}.
\]
These slot vectors are encoded offline.
Algorithm~\ref{alg:bsgs_vmm} computes the products while
preserving interleaved row packing. With rotation keys
for the required offsets, it uses $n$ ct--pt
multiplications, $n-1$ additions, and $b+g-2$ rotations. For a single weight block, a near-balanced split gives $O(\sqrt{n})$ rotations.
For blockwise projections, we select the split
using Eq.~\eqref{eq:bsgs_rotation_count}. 

We prove that Algorithm~\ref{alg:bsgs_vmm} returns
\begin{equation}
    \Dec(\ct{y_{\mathrm{I}}})
    \approx
    \Interleave{B}\!\left(
        (\vct{x}^{(r)}W)_{r\in\idx{B}}
    \right).
    \label{eq:bsgs_correctness}
\end{equation}
We first establish the identity in exact slot arithmetic.
The approximate equality accounts for CKKS encoding and
evaluation errors.

\paragraph{Rotation compatibility.}
Since $S=nB$, for any $k\in\ZZ$,
\begin{align}
    \left(
        \Rot_{kB}(\vct{x}_{\mathrm{I}})
    \right)_{tB+r}
    &=
    (\vct{x}_{\mathrm{I}})_{((t+k)\bmod n)B+r}
    \notag\\
    &=x_{(t+k)\bmod n}^{(r)}.
\end{align}
Hence, a physical rotation by $kB$ applies $\Rot_k$
independently to each logical row. Slotwise addition
and multiplication also preserve these batch lanes.

\paragraph{Diagonal identity.}
Let $W=(w_{u,t})$. By definition,
\[
    (\vct{d}_k)_t=w_{(t+k)\bmod n,t}.
\]
For each output coordinate $t\in\idx{n}$,
\begin{align}
    \left(
        \sum_{k\in\idx{n}}
        \Rot_k(\vct{x}^{(r)})\had\vct{d}_k
    \right)_t
    &=
    \sum_{k\in\idx{n}}
        x_{(t+k)\bmod n}^{(r)}
        w_{(t+k)\bmod n,t}
    \notag\\
    &=
    \sum_{u\in\idx{n}}
        x_u^{(r)}w_{u,t}
    \notag\\
    &=(\vct{x}^{(r)}W)_t.
\end{align}

\paragraph{BSGS decomposition.}
By rotation compatibility, $\ct{u_i}$ represents
$\Rot_i(\vct{x}^{(r)})$ in batch lane $r$.
The logical row
represented by $\ct{t_j}$ in this lane is
\begin{equation}
    \vct{t}_j^{(r)}
    =
    \sum_{i\in\idx{b}}
        \Rot_i(\vct{x}^{(r)})
        \had
        \Rot_{-jb}(\vct{d}_{jb+i}).
\end{equation}
The giant-step rotation $\HERot_{jbB}$ applies
$\Rot_{jb}$ to this logical row. Since rotations
distribute over addition and Hadamard multiplication,
the output in lane $r$ equals
\begin{align}
    \sum_{j\in\idx{g}}
        \Rot_{jb}(\vct{t}_j^{(r)})
    &=
    \sum_{j\in\idx{g}}\sum_{i\in\idx{b}}
        \Rot_{jb+i}(\vct{x}^{(r)})
        \had\vct{d}_{jb+i}
    \notag\\
    &=
    \sum_{k\in\idx{n}}
        \Rot_k(\vct{x}^{(r)})
        \had\vct{d}_k
    \notag\\
    &=\vct{x}^{(r)}W.
\end{align}
The second equality follows from the unique decomposition
$k=jb+i$, with $j\in\idx{g}$ and $i\in\idx{b}$.
No operation mixes batch lanes, so the output retains
interleaved row packing.

Replacing exact slot operations with their CKKS
counterparts yields Eq.~\eqref{eq:bsgs_correctness}.
For blockwise multiplication, correctness follows by
applying the same identity to each padded block and
accumulating the products over input blocks.

\paragraph{Cross-block rotation reuse.}
Homomorphic rotations incur key-switching overhead.
For blockwise projections, we therefore choose the
BSGS parameters according to the numbers of input
and output ciphertexts, rather than optimizing
each weight block independently.

Let $c_{\mathrm{in}}$ and $c_{\mathrm{out}}$
denote the input and output ciphertext counts
of one jointly evaluated blockwise projection
over a batch of $B$ examples.
For $\alpha\in\idx{c_{\mathrm{in}}}$ and
$\beta\in\idx{c_{\mathrm{out}}}$, let
$W_{\alpha,\beta}\in\RR^{n\times n}$ be the
corresponding padded weight block.
The padded input block in lane $r$ is
$\vct{x}_{\alpha}^{(r)}\in\RR^n$, and the
$\beta$-th output block satisfies
\begin{equation}
    \vct{y}_{\beta}^{(r)}
    =
    \sum_{\alpha\in\idx{c_{\mathrm{in}}}}
        \vct{x}_{\alpha}^{(r)}W_{\alpha,\beta}.
    \label{eq:bsgs_blockwise_product}
\end{equation}
All blocks use the same $(n,B)$ layout and a
common BSGS split $bg=n$.

Let $\ct{x_{\alpha,\mathrm{I}}}$ encrypt the
interleaving of
$(\vct{x}_{\alpha}^{(r)})_{r\in\idx{B}}$.
For each input ciphertext, we compute
\begin{equation}
    \ct{u_{\alpha,i}}
    \gets
    \HERot_{iB}(\ct{x_{\alpha,\mathrm{I}}}),
    \qquad i\in\idx{b},
\end{equation}
where the zero-offset rotation is the identity.
These baby-step rotations are reused across all
output blocks.

Define $\vct{p}_{\alpha,\beta;j,i}$ by the
preceding plaintext construction with
$W=W_{\alpha,\beta}$.
For each output block $\beta$ and giant-step
index $j\in\idx{g}$, we accumulate contributions
from all input blocks before applying the
giant-step rotation:
\begin{equation}
\begin{aligned}
    \ct{t_{\beta,j}}
    &\gets
    \sum_{\alpha\in\idx{c_{\mathrm{in}}}}
    \sum_{i\in\idx{b}}
        \PlainMult\!\left(
            \ct{u_{\alpha,i}},
            \vct{p}_{\alpha,\beta;j,i}
        \right),\\
    \ct{y_{\beta,\mathrm{I}}}
    &\gets
    \ct{t_{\beta,0}}
    +
    \sum_{j=1}^{g-1}
        \HERot_{jbB}(\ct{t_{\beta,j}}).
\end{aligned}
\label{eq:bsgs_cross_block_accumulation}
\end{equation}
Ciphertext sums denote repeated $\Add$.
This reordering preserves correctness because
rotations distribute over addition.

With rotation keys for the required offsets,
the baby steps require
$c_{\mathrm{in}}(b-1)$ rotations, while the
giant steps require
$c_{\mathrm{out}}(g-1)$ rotations.
The total number of nonzero ciphertext rotations is
\begin{equation}
    R_{\mathrm{rot}}(b,g)
    =
    c_{\mathrm{in}}(b-1)
    +
    c_{\mathrm{out}}(g-1),
    \qquad bg=n.
    \label{eq:bsgs_rotation_count}
\end{equation}
This count applies to the entire batch and does
not incur an additional factor of $B$.
Offline plaintext rotations, packing conversion,
and scale management are excluded.

Ignoring the integer and boundary constraints,
the continuous balancing point is
\begin{equation}
    b_0
    =
    \sqrt{\frac{n c_{\mathrm{out}}}
                 {c_{\mathrm{in}}}},
    \qquad
    g_0
    =
    \sqrt{\frac{n c_{\mathrm{in}}}
                 {c_{\mathrm{out}}}}.
\end{equation}
We select a feasible factorization by minimizing
the rotation count over positive divisors of $n$:
\begin{equation}
\begin{aligned}
    b^\star
    &\in
    \underset{\substack{b\in\ZZ_{>0}\\b\mid n}}
    {\operatorname{arg\,min}}
    \left[
        c_{\mathrm{in}}(b-1)
        +
        c_{\mathrm{out}}
        \left(\frac{n}{b}-1\right)
    \right],\\
    g^\star
    &=n/b^\star.
\end{aligned}
\label{eq:bsgs_parameter_selection}
\end{equation}
Thus, more input ciphertexts favor a smaller
baby-step width, whereas more output ciphertexts
favor fewer giant-step groups.
When the input and output ciphertext counts
are equal, the rule reduces to a near-balanced
factorization of $n$.

\section{Layout-Compatible KV Cache via Online Softmax}
\label{app:online_softmax}

Algorithm~\ref{alg:layout_softmax} implements both paths and all ciphertexts use the interleaved layouts; the subscript $\mathrm{I}$ is omitted for brevity. For a single prefill-sequence block, we use a shared power-of-two capacity $n\ge\max(m,d_h)$ with $nB=S$.
Each prefill-cache column is zero-padded along the sequence
axis from $m$ to $n$ entries per batch lane, while each
row-packed query, key, and value is zero-padded along the
feature axis from $d_h$ to $n$ entries per batch lane,
using the same batch ordering and stride $B$ in both layouts.
The post-exponentiation mask $\vct{m}_{\mathrm{pre}}$
retains only the first $m$ logical positions within
each batch lane, ensuring that padded sequence
positions contribute to neither the numerator
nor the denominator.
Here, $\Reduce_{n,B}$ broadcasts each batch lane's
sum across all $n$ logical positions within that
lane, using rotation offsets $B,2B,\ldots,nB/2$.
The plaintext mask $\vct{m}_j$ retains logical
position $j$ within each batch lane, while
$\vct{m}_{\mathrm{pre}}$ retains valid prefill positions.
Here, $\vct{c}=d_h^{-1/2}\vct{1}_S$, 
$\ExpApprox$ and $\InvApprox$ denote homomorphic
approximations of the exponential and reciprocal functions.
Ciphertext sums denote repeated $\Add$.

After both paths, the numerator accumulator
$\ct{u}$ represents the zero-padded vector
$\vct{u}_{\mathcal{P}}^{(r)}
+\vct{u}_{\mathcal{D}}^{(r)}$ in lane $r$.
The denominator accumulator $\ct{w}$ represents
$\omega_{\mathcal{P}}^{(r)}
+\omega_{\mathcal{D}}^{(r)}$, broadcast across
all $n$ logical positions within that lane.
The final multiplication therefore implements
the shared normalization in
Section~\ref{sec:online_softmax}.

\begin{algorithm}[t]
\caption{Layout-compatible online softmax attention}
\label{alg:layout_softmax}
\begin{algorithmic}[1]
\Require Interleaved row-packed query $\ct{q}$ and decode pairs
    $(\ct{k_\tau},\ct{v_\tau})_{\tau\in\mathcal{D}}$
\Require Interleaved column-packed prefill cache
    $(\ct{k_j^{\mathrm{pre}}},
      \ct{v_j^{\mathrm{pre}}})_{j\in\idx{d_h}}$
\Ensure Attention output $\ct{o}$ in interleaved row packing

\Statex \textbf{Column-packed prefill-cache path:}
\State $(\ct{r_j})_{j\in\idx{n}}
    \gets \Replicate_{n,B}(\ct{q})$
\State $\ct{s_{\mathrm{pre}}} \gets
    \sum_{j\in\idx{d_h}}
    \Mult(\ct{r_j},\ct{k_j^{\mathrm{pre}}})$
\State $\ct{s_{\mathrm{pre}}} \gets
    \PlainMult(\ct{s_{\mathrm{pre}}},\vct{c})$
\State $\ct{e_{\mathrm{pre}}} \gets
    \ExpApprox(\ct{s_{\mathrm{pre}}})$
\State $\ct{e_{\mathrm{pre}}} \gets
    \PlainMult(\ct{e_{\mathrm{pre}}},
              \vct{m}_{\mathrm{pre}})$
\State $\ct{w} \gets
    \Reduce_{n,B}(\ct{e_{\mathrm{pre}}})$
\For{$j=0,\ldots,d_h-1$}
    \State $\ct{f_j} \gets
        \Reduce_{n,B}\!\left(
            \Mult(\ct{e_{\mathrm{pre}}},
                  \ct{v_j^{\mathrm{pre}}})
        \right)$
\EndFor
\State $\ct{u} \gets
    \sum_{j\in\idx{d_h}}
    \PlainMult(\ct{f_j},\vct{m}_j)$

\Statex \textbf{Row-packed decode-KV path:}
\For{$\tau\in\mathcal{D}$}
    \State $\ct{s_\tau} \gets
        \Reduce_{n,B}\!\left(
            \Mult(\ct{q},\ct{k_\tau})
        \right)$
    \State $\ct{s_\tau} \gets
        \PlainMult(\ct{s_\tau},\vct{c})$
    \State $\ct{e_\tau} \gets
        \ExpApprox(\ct{s_\tau})$
    \State $\ct{u} \gets
        \Add\!\left(
            \ct{u},
            \Mult(\ct{e_\tau},\ct{v_\tau})
        \right)$
    \State $\ct{w} \gets
        \Add(\ct{w},\ct{e_\tau})$
\EndFor

\Statex \textbf{Shared normalization:}
\State $\ct{o} \gets
    \Mult(\ct{u},\InvApprox(\ct{w}))$
\State \Return $\ct{o}$
\end{algorithmic}
\end{algorithm}

\section{Additional Experimental Details and Analysis}
\label{app:experiments}

This appendix supplements Section~\ref{sec:exp} with the full
implementation configuration, numerical error profiles, and
runtime analyses. The error profiles support the accuracy
recovery results, while the runtime analyses connect the
measured speedups to multi-step behavior and layer execution.

\subsection{Implementation Details}
\label{app:exp_details}

\paragraph{CKKS configuration.}
We use a polynomial modulus degree of $N=2^{16}$, providing
$2^{15}$ complex-valued slots per ciphertext, and a 1743-bit
coefficient modulus to target 128-bit security, following
the Homomorphic Encryption Standard~\citep{albrecht2022homomorphic}.
The initial scale is $2^{46}$.
We adopt scale propagation~\citep{bossuat2021efficient} to
manage scale and noise growth throughout homomorphic evaluation.

\paragraph{CPU implementation.}
The CPU implementation is written in C++ using
Microsoft SEAL~\citep{seal} for CKKS operations and
FHE-MP-CNN~\citep{lee2022low} for bootstrapping.
OpenMP~\citep{dagum1998openmp} enables multi-threaded execution on an AMD EPYC 9755 128-Core Processor.
\paragraph{GPU implementation}
We implement CKKS operations and bootstrapping using PhantomFHE \citep{DBLP:journals/tdsc/YangSDZLZ24}. All reported online computation is performed on a single NVIDIA H200. Offline preprocessing and auxiliary storage are excluded from the reported online latency.

\paragraph{Training and selection.}
GSM8K-Aug~\citep{deng2024explicit} augments the original
GSM8K~\citep{cobbe2021training} training set to approximately 385K examples.
The 3B server produces 6 latent states per question,
which condition the client's Hidden-Prefix (HP) and
Latent-to-CoT (L2C) branches.
The selector is fitted and calibrated on GSM8K-Aug splitdev
and applied unchanged to GSM-Hard, MultiArith, and SVAMP.
Oracle selection in Table~\ref{tab:plaintext_results} counts
an example as correct whenever either branch succeeds.

\subsection{Cross-Model Generality}
\label{app:cross_model_result}
We extend \method{} to two latent reasoning servers beyond the main Llama
experiments: \textbf{SIM-CoT (CODI) on Qwen3-4B} and
\textbf{SIM-CoT (Coconut) on GPT-2}.
The Qwen server transfers 6 reasoning latents to Qwen3-0.6B,
while the GPT-2 server transfers 10 reasoning latents to Pythia-14M.
These experiments cover different latent reasoning methods, base
models, and server--client scales.

\begin{table}[ht]
\centering
\caption{\textbf{Generality across latent reasoning models.}
GSM8K-Aug accuracy (\%) and recovery (\%), defined as
$100\,\mathrm{Acc}_{\mathrm{client}}/\mathrm{Acc}_{\mathrm{server}}$.}
\label{tab:cross_model_generality}
\medskip
\begin{minipage}[t]{0.48\linewidth}
\centering
\small
\textbf{(a) SIM-CoT (CODI)}\\[2pt]
Qwen3-4B$^{\dagger}$ $\rightarrow$ Qwen3-0.6B\\[5pt]
\setlength{\tabcolsep}{3pt}
\renewcommand{\arraystretch}{1.1}
\begin{tabular*}{\linewidth}{@{\extracolsep{\fill}}lrr@{}}
\toprule
Model & GSM8K-Aug & Recovery \\
\midrule
Server (4B) & 59.59 & 100.00 \\
Client (0.6B) & \textbf{60.88} & \textbf{102.16} \\
\bottomrule
\end{tabular*}
\end{minipage}
\hfill
\begin{minipage}[t]{0.48\linewidth}
\centering
\small
\textbf{(b) SIM-CoT (Coconut)}\\[2pt]
GPT-2 $\rightarrow$ Pythia-14M\\[5pt]
\setlength{\tabcolsep}{3pt}
\renewcommand{\arraystretch}{1.1}
\begin{tabular*}{\linewidth}{@{\extracolsep{\fill}}lrr@{}}
\toprule
Model & GSM8K-Aug & Recovery \\
\midrule
Server (124M) & 44.30 & 100.00 \\
Client (14M) & \textbf{43.59} & \textbf{98.40} \\
\bottomrule
\end{tabular*}
\end{minipage}

\smallskip
\begin{minipage}{\linewidth}
\small
$^{\dagger}$We reproduced SIM-CoT (CODI) on Qwen3-4B to obtain this server.
\end{minipage}
\end{table}

Table~\ref{tab:cross_model_generality} shows that both clients recover essentially all of their corresponding server models' accuracy. The 0.6B Qwen client achieves 60.88\% accuracy, corresponding to 102.16\% recovery, while the 14M Pythia client achieves 43.59\% accuracy with 98.40\% recovery. The Qwen result demonstrates that \method{} generalizes to a different base model, while the GPT-2--Pythia result further shows cross-family transfer through Coconut's reasoning latents. Together, these results support the generality of \method{} across model architectures and families.

\subsection{Scaling to larger servers}
\label{app:server_scaling}

Scaling to Llama-3-8B was constrained by reproducibility issues with the publicly released SIM-CoT checkpoint, which did not achieve the reported performance under our evaluation and reproduction. Moreover, SIM-CoT results on larger Llama models still exhibit a GSM8K-Aug accuracy gap between latent reasoning and SFT-CoT. We therefore conduct the main TELEX evaluation with 3B--4B server models, while using GPT-2 as a complementary smaller-scale study.

\subsection{Error Analysis}
\label{app:exp_error}

\begin{figure}[t]
    \centering
    \includegraphics[width=\linewidth]{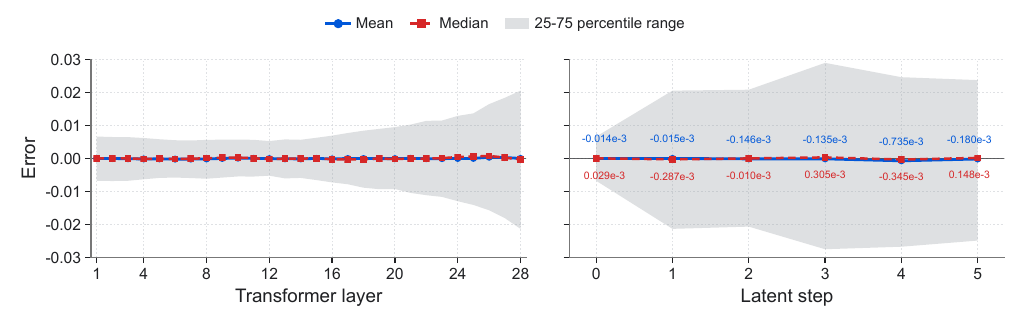}
    \caption{FHE error across transformer layers during the first
    decoding step (left) and across latent steps (right).}
    \label{fig:error_trends}
\end{figure}

Figure~\ref{fig:error_trends} characterizes FHE error across
transformer layers during the first decoding step and
across successive latent steps.
Across layers, errors remain approximately centered
around zero, while their spread increases in deeper layers.
Across latent steps, the range peaks at step~3
and then narrows rather than growing monotonically.
The absolute mean remains below $7.4\times10^{-4}$ across
all plotted latent steps, indicating little systematic
drift.
Together with the 99.4\% accuracy recovery under FHE in
Table~\ref{tab:reasoning_accuracy}, these profiles support
the numerical stability of multi-step latent transfer.

\subsection{Runtime Analysis}
\label{app:exp_runtime}

\subsubsection{Multi-step Decoding}
\label{app:exp_stepwise}

\begin{figure}[t]
    \centering
    \includegraphics[width=0.6\linewidth]{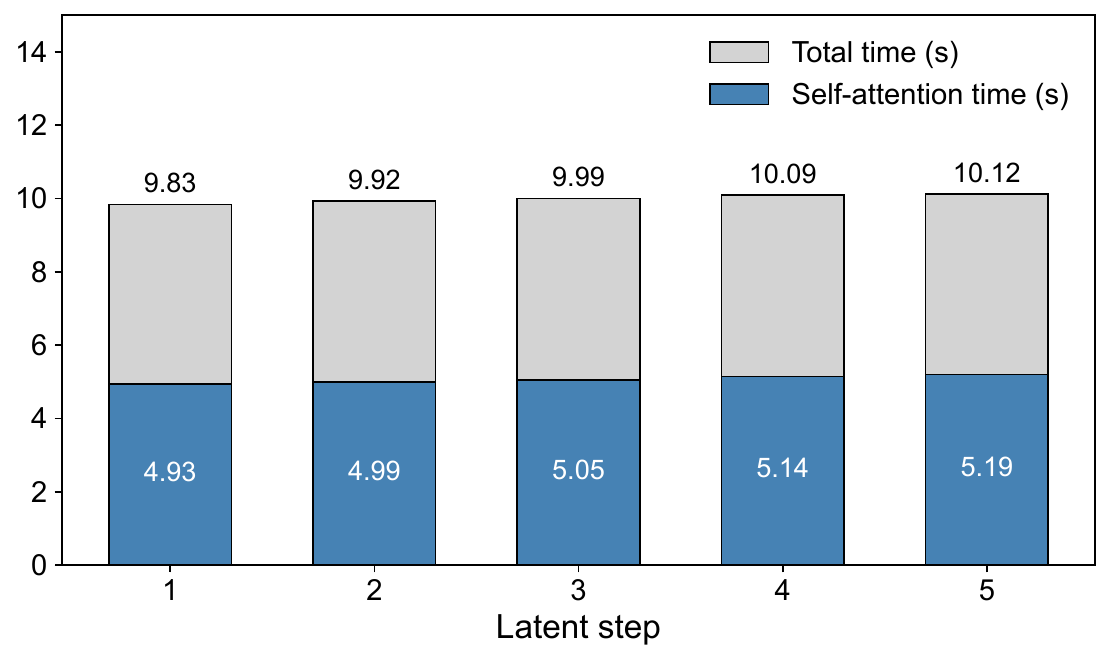}
    \caption{Per-step decoding time of \method.
    Total time remains nearly constant over the five steps,
    increasing from 9.83 to 10.12\,s.}
    \label{fig:attention_timing}
\end{figure}

The six-state trajectory consists of one latent produced by prefill and five subsequent decoding steps.Figure~\ref{fig:attention_timing} extends the first-step
comparison in Table~\ref{tab:telex-moai-step1} to five decoding steps.
Per-step time increases only from 9.83 to 10.12\,s,
showing that the low decoding cost is maintained as the
latent trajectory progresses.
attention accounts for approximately 50.7\% of the
total runtime across these steps and remains a major
optimization target.

\subsubsection{Runtime Breakdown of a Transformer Layer}
\label{sec:layer_runtime_breakdown}

Table~\ref{tab:layer_breakdown} reports operation-level GPU
times and ciphertext-level transitions for the first decoding
step of one Llama-3.2-3B transformer layer at batch size 256.
The operation groups sum to 89.83\,s, or approximately
0.35\,s per input.
This trace complements the stack-level operator comparison
in Table~\ref{tab:telex-moai-step1} by exposing query-layout
expansion, arithmetic evaluation, and level scheduling.

\paragraph{Runtime distribution.}
The self-attention component takes 59.08\,s (65.8\%), the FFN
29.43\,s (32.8\%), and the two RMSNorm blocks 1.32\,s (1.5\%).
The self-attention and FFN totals include their projections
and boundary bootstraps; Table~\ref{tab:telex-moai-step1}
instead separates these costs into operator groups.
Query replication for prefix-cache attention takes
24.85\,s (27.7\% of the layer total).
The two boundary vector bootstraps each take 14.01\,s,
totaling 28.02\,s (31.2\%), while the four ct--pt projection
groups---Q/K/V, attention output, gate/up, and down---take
23.70\,s (26.4\%).
Together, these three categories account for 85.2\% of the
layer runtime and identify the main costs of the packed
decoding pipeline.

\paragraph{Level scheduling.}
The trace records both arithmetic level consumption and
explicit level alignment.
We use modulus switching to lower the ciphertext level
where the remaining computation permits, accelerating
subsequent evaluation.
For example, the FFN transition $20\to10\to9$ first switches
to level 10 for faster evaluation; the gate/up projections
then consume one level.
In each RMSNorm block, the inverse-RMS factor is bootstrapped
before multiplication with the preserved input.
The attention and FFN updates are refreshed separately at
their respective boundaries.
These schedules connect the reported operation times to
the level management used during decoding.

\begin{table}
\centering
\caption{
Runtime breakdown and multiplicative depth change of \method{}
for the first decoding step of a Llama-3.2-3B transformer layer with
a batch size of 256.
Ct--pt and ct--ct denote ciphertext--plaintext and
ciphertext--ciphertext operations, respectively;
VMM denotes vector--matrix multiplication.
The branch columns represent logical dataflow paths within
each component and do not imply concurrent execution.
A transition $\ell_{\mathrm{in}}\to\ell_{\mathrm{out}}$
indicates the ciphertext level before and after an operation.
A timing entry spanning multiple rows gives the aggregate
time of that operation group and is counted only once.
The amortized time is obtained by dividing the total by 256 inputs.
}
\label{tab:layer_breakdown}
\begin{adjustbox}{max width=\linewidth}
\begin{tabular}{lllllc}

\toprule
\multicolumn{1}{c}{\multirow{2}{*}{Component}}
& \multicolumn{2}{c}{Operation}
& \multicolumn{2}{c}{Depth}
& \multicolumn{1}{c}{\multirow{2}{*}{GPU time (s)}} \\
\cmidrule(lr){2-3}
\cmidrule(lr){4-5}

\multicolumn{1}{c}{}
& \multicolumn{1}{c}{Branch 1}
& \multicolumn{1}{c}{Branch 2}
& Branch 1
& Branch 2
& \multicolumn{1}{c}{} \\
\midrule

% ==================== RMSNorm ====================
\multirow{5}{*}{RMSNorm}
& -
& Square
& -
& $18\to17$
& \multirow[c]{2}{*}{0.03} \\

& -
& Reduce \& Mean
& -
& $17\to16$
& \\
\cmidrule(lr){6-6}

& -
& InvSqrt
& -
& $16\to1$
& \multirow[c]{2}{*}{0.59} \\

& -
& Bootstrapping
& -
& $1\to21$
& \\
\cmidrule(lr){6-6}

& Ct-ct Hadamard Product
& -
& $21\to20$
& -
& 0.04 \\

\midrule

% ==================== Self Attention ====================
\multirow{11}{*}{Self Attention}
& Ct-pt VMM
& -
& $20\to19$
& -
& 7.30 \\

& -
& Replicate
& -
& $19\to18$
& 24.85 \\

\cmidrule(lr){6-6}

& Ct-ct Hadamard Product
& Ct-ct VMM
& $19\to18$
& $18\to17$
& \multirow[c]{5}{*}{11.40} \\

& Reduce
& Exp
& $18\to18$
& $17\to9$
& \\

& Exp
& Reduce
& $18\to10$
& $9\to9$
& \\

& Ct-ct Hadamard Product
& Ct-ct Hadamard Product
& $10\to9$
& $9\to8$
& \\

& -
& Reduce
& -
& $8\to8$
& \\
\cmidrule(lr){6-6}

& Merge \& Inv
& Mask \& Merge
& $8\to4$
& $8\to7$
& \multirow[c]{2}{*}{0.15} \\

& Ct-ct Hadamard Product
& -
& $4\to3$
& -
& \\
\cmidrule(lr){6-6}

& Ct-pt VMM
& -
& $3\to2$
& -
& 1.37 \\

& Bootstrapping
& -
& $2\to1\to21$
& -
& 14.01 \\

\midrule

% ==================== RMSNorm ====================
RMSNorm
& \multicolumn{2}{l}{Same procedure as previous RMSNorm}
& \multicolumn{2}{l}{$21\to20$}
& 0.66 \\

\midrule

% ==================== FFN ====================
\multirow{5}{*}{FFN}
& Ct-pt VMM
& -
& $20\to10\to9$
& -
& 11.51 \\

\cmidrule(lr){6-6}

& -
& SiLU
& -
& $9\to3$
& \multirow[c]{2}{*}{0.39} \\

& Ct-ct Hadamard Product
& -
& $3\to2$
& -
& \\
\cmidrule(lr){6-6}

& Ct-pt VMM
& -
& $2\to1$
& -
& 3.52 \\

& Bootstrapping
& -
& $1\to21$
& -
& 14.01 \\

\midrule

% ==================== Total ====================
\multicolumn{5}{l}{Total}
& 89.83 \\

\multicolumn{5}{l}{Total (Amortized to 256 inputs)}
& 0.35 \\

\bottomrule

\end{tabular}
\end{adjustbox}
\end{table}

%% file: reference.bib
@misc{openai2024gpt4o,
  author       = {{OpenAI}},
  title        = {Hello {GPT-4o}},
  year         = {2024},
  month        = may,
  url          = {https://openai.com/index/hello-gpt-4o/}
}

@misc{google2024gemini15,
  author       = {{Google}},
  title        = {Our Next-Generation Model: {Gemini 1.5}},
  year         = {2024},
  month        = feb,
  url          = {https://blog.google/technology/ai/google-gemini-next-generation-model-february-2024/}
}

@misc{anthropic2024claude35sonnet,
  author       = {{Anthropic}},
  title        = {{Claude 3.5 Sonnet}},
  year         = {2024},
  url          = {https://www.anthropic.com/news/claude-3-5-sonnet}
}

@article{lin1991divergence,
  title={Divergence measures based on the Shannon entropy},
  author={Lin, Jianhua},
  journal={IEEE Transactions on Information theory},
  volume={37},
  number={1},
  pages={145--151},
  year={1991},
  publisher={IEEE}
}

@article{raffel2020exploring,
  title={Exploring the limits of transfer learning with a unified text-to-text transformer},
  author={Raffel, Colin and Shazeer, Noam and Roberts, Adam and Lee, Katherine and Narang, Sharan and Matena, Michael and Zhou, Yanqi and Li, Wei and Liu, Peter J},
  journal={Journal of machine learning research},
  volume={21},
  number={140},
  pages={1--67},
  year={2020}
}

@misc{meta2024llama32,
  author       = {{Meta}},
  title        = {Llama 3.2: Revolutionizing Edge AI and Vision with Open, Customizable Models},
  year         = {2024},
  howpublished = {\url{https://ai.meta.com/blog/llama-3-2-connect-2024-vision-edge-mobile-devices/}},
  note         = {Meta AI}
}

@article{yang2025qwen3,
  title={Qwen3 technical report},
  author={Yang, An and Li, Anfeng and Yang, Baosong and Zhang, Beichen and Hui, Binyuan and Zheng, Bo and Yu, Bowen and Gao, Chang and Huang, Chengen and Lv, Chenxu and others},
  journal={arXiv preprint arXiv:2505.09388},
  year={2025}
}

@article{dao2022flashattention,
  title={Flashattention: Fast and memory-efficient exact attention with io-awareness},
  author={Dao, Tri and Fu, Dan and Ermon, Stefano and Rudra, Atri and R{\'e}, Christopher},
  journal={Advances in neural information processing systems},
  volume={35},
  pages={16344--16359},
  year={2022}
}

@article{milakov2018online,
  title={Online normalizer calculation for softmax},
  author={Milakov, Maxim and Gimelshein, Natalia},
  journal={arXiv preprint arXiv:1805.02867},
  year={2018}
}

@article{lin2024critical,
  title={Critical Tokens Matter: Token-Level Contrastive Estimation Enhances LLM's Reasoning Capability},
  author={Lin, Zicheng and Liang, Tian and Xu, Jiahao and Lin, Qiuzhi and Wang, Xing and Luo, Ruilin and Shi, Chufan and Li, Siheng and Yang, Yujiu and Tu, Zhaopeng},
  journal={arXiv preprint arXiv:2411.19943},
  year={2024}
}

@article{zhang2026soft,
  title={Soft thinking: Unlocking the reasoning potential of llms in continuous concept space},
  author={Zhang, Zhen and He, Xuehai and Yan, Weixiang and Shen, Ao and Zhao, Chenyang and Wang, Xin},
  journal={Advances in Neural Information Processing Systems},
  volume={38},
  pages={168990--169012},
  year={2026}
}

@article{deng2024explicit,
  title={From explicit cot to implicit cot: Learning to internalize cot step by step},
  author={Deng, Yuntian and Choi, Yejin and Shieber, Stuart},
  journal={arXiv preprint arXiv:2405.14838},
  year={2024}
}

@article{cobbe2021training,
  title={Training verifiers to solve math word problems},
  author={Cobbe, Karl and Kosaraju, Vineet and Bavarian, Mohammad and Chen, Mark and Jun, Heewoo and Kaiser, Lukasz and Plappert, Matthias and Tworek, Jerry and Hilton, Jacob and Nakano, Reiichiro and others},
  journal={arXiv preprint arXiv:2110.14168},
  year={2021}
}

@inproceedings{patel2021nlp,
  title={Are NLP models really able to solve simple math word problems?},
  author={Patel, Arkil and Bhattamishra, Satwik and Goyal, Navin},
  booktitle={Proceedings of the 2021 conference of the North American chapter of the association for computational linguistics: human language technologies},
  pages={2080--2094},
  year={2021}
}

@inproceedings{gao2023pal,
  title={Pal: Program-aided language models},
  author={Gao, Luyu and Madaan, Aman and Zhou, Shuyan and Alon, Uri and Liu, Pengfei and Yang, Yiming and Callan, Jamie and Neubig, Graham},
  booktitle={International conference on machine learning},
  pages={10764--10799},
  year={2023},
  organization={PMLR}
}

@inproceedings{roy2015solving,
  title={Solving general arithmetic word problems},
  author={Roy, Subhro and Roth, Dan},
  booktitle={Proceedings of the 2015 conference on empirical methods in natural language processing},
  pages={1743--1752},
  year={2015}
}

@inproceedings{hao2025coconut,
  title     = {Training Large Language Models to Reason in a Continuous Latent Space},
  author    = {Hao, Shibo and Sukhbaatar, Sainbayar and Su, DiJia and Li, Xian and Hu, Zhiting and Weston, Jason and Tian, Yuandong},
  booktitle = {Conference on Language Modeling (COLM)},
  year      = {2025}
}

@inproceedings{wei2026sim,
  title={Sim-cot: Supervised implicit chain-of-thought},
  author={Wei, Xilin and Liu, Xiaoran and Zang, Yuhang and Dong, Xiaoyi and Cao, Yuhang and Wang, Jiaqi and Qiu, Xipeng and Lin, Dahua},
  booktitle={International Conference on Learning Representations},
  volume={2026},
  pages={56721--56742},
  year={2026}
}

@article{deng2023implicit,
  title={Implicit chain of thought reasoning via knowledge distillation},
  author={Deng, Yuntian and Prasad, Kiran and Fernandez, Roland and Smolensky, Paul and Chaudhary, Vishrav and Shieber, Stuart},
  journal={arXiv preprint arXiv:2311.01460},
  year={2023}
}

@inproceedings{shen2025codi,
  title={Codi: Compressing chain-of-thought into continuous space via self-distillation},
  author={Shen, Zhenyi and Yan, Hanqi and Zhang, Linhai and Hu, Zhanghao and Du, Yali and He, Yulan},
  booktitle={Proceedings of the 2025 Conference on Empirical Methods in Natural Language Processing},
  pages={677--693},
  year={2025}
}

@inproceedings{xu2025softcot,
  title={Softcot: Soft chain-of-thought for efficient reasoning with llms},
  author={Xu, Yige and Guo, Xu and Zeng, Zhiwei and Miao, Chunyan},
  booktitle={Proceedings of the 63rd Annual Meeting of the Association for Computational Linguistics (Volume 1: Long Papers)},
  pages={23336--23351},
  year={2025}
}

@article{tan2026think,
  title={Think silently, think fast: Dynamic latent compression of llm reasoning chains},
  author={Tan, Wenhui and Li, Jiaze and Ju, Jianzhong and Luo, Zhenbo and Song, Ruihua and Luan, Jian},
  journal={Advances in Neural Information Processing Systems},
  volume={38},
  pages={4646--4668},
  year={2026}
}

@inproceedings{giannou2023looped,
  title={Looped transformers as programmable computers},
  author={Giannou, Angeliki and Rajput, Shashank and Sohn, Jy-yong and Lee, Kangwook and Lee, Jason D and Papailiopoulos, Dimitris},
  booktitle={International Conference on Machine Learning},
  pages={11398--11442},
  year={2023},
  organization={PMLR}
}

@article{zhu2025scaling,
  title={Scaling latent reasoning via looped language models},
  author={Zhu, Rui-Jie and Wang, Zixuan and Hua, Kai and Zhang, Tianyu and Li, Ziniu and Que, Haoran and Wei, Boyi and Wen, Zixin and Yin, Fan and Xing, He and others},
  journal={arXiv preprint arXiv:2510.25741},
  year={2025}
}

@inproceedings{
jeddi2026loopformer,
title={LoopFormer: Elastic-Depth Looped Transformers for Latent Reasoning via Shortcut Modulation},
author={Ahmadreza Jeddi and Marco Ciccone and Babak Taati},
booktitle={The Fourteenth International Conference on Learning Representations},
year={2026},
url={https://openreview.net/forum?id=RzYXb5YWBs}
}

@inproceedings{du2026enabling,
  title={Enabling agents to communicate entirely in latent space},
  author={Du, Zhuoyun and Wang, Runze and Bai, Huiyu and Cao, Zouying and Zhu, Xiaoyong and Cheng, Yu and Zheng, Bo and Chen, Wei and Ying, Haochao},
  booktitle={Proceedings of the 64th Annual Meeting of the Association for Computational Linguistics (Volume 1: Long Papers)},
  pages={27106--27129},
  year={2026}
}

@misc{rosetta2026Yu,
      author = {Jiangrui Yu and Baosheng Zhang and Liang Kong and Lin Ding and Yi Chen and Ye Yu and Mingzhe Zhang and Meng Li},
      title = {{ROSETTA}: Efficient and Accurate Privacy-Preserving {LLM} Decoding via Hybrid {CKKS}/{TFHE} Evaluation},
      howpublished = {Cryptology {ePrint} Archive, Paper 2026/2047},
      year = {2026},
      doi = {10.1145/3830454.3846549},
      url = {https://eprint.iacr.org/2026/2047}
}

@incollection{albrecht2022homomorphic,
  title={Homomorphic encryption standard},
  author={Albrecht, Martin and Chase, Melissa and Chen, Hao and Ding, Jintai and Goldwasser, Shafi and Gorbunov, Sergey and Halevi, Shai and Hoffstein, Jeffrey and Laine, Kim and Lauter, Kristin and others},
  booktitle={Protecting privacy through homomorphic encryption},
  pages={31--62},
  year={2022},
  publisher={Springer}
}

@inproceedings{bossuat2021efficient,
  title={Efficient bootstrapping for approximate homomorphic encryption with non-sparse keys},
  author={Bossuat, Jean-Philippe and Mouchet, Christian and Troncoso-Pastoriza, Juan and Hubaux, Jean-Pierre},
  booktitle={Annual International Conference on the Theory and Applications of Cryptographic Techniques},
  pages={587--617},
  year={2021},
  organization={Springer}
}

@inproceedings{cheon2017homomorphic,
  title={Homomorphic encryption for arithmetic of approximate numbers},
  author={Cheon, Jung Hee and Kim, Andrey and Kim, Miran and Song, Yongsoo},
  booktitle={International conference on the theory and application of cryptology and information security},
  pages={409--437},
  year={2017},
  organization={Springer}
}

@misc{seal,
  author       = {{Microsoft Research}},
  title        = {{Microsoft SEAL} (Release 4.1)},
  year         = {2023},
  month        = jan,
  howpublished = {\url{https://github.com/microsoft/SEAL}},
  note         = {Microsoft Research, Redmond, WA}
}

@inproceedings{lee2022low,
  title={Low-complexity deep convolutional neural networks on fully homomorphic encryption using multiplexed parallel convolutions},
  author={Lee, Eunsang and Lee, Joon-Woo and Lee, Junghyun and Kim, Young-Sik and Kim, Yongjune and No, Jong-Seon and Choi, Woosuk},
  booktitle={International Conference on Machine Learning},
  pages={12403--12422},
  year={2022},
  organization={PMLR}
}

@article{DBLP:journals/tdsc/YangSDZLZ24,
  author       = {Hao Yang and
                  Shiyu Shen and
                  Wangchen Dai and
                  Lu Zhou and
                  Zhe Liu and
                  Yunlei Zhao},
  title        = {Phantom: {A} CUDA-Accelerated Word-Wise Homomorphic Encryption Library},
  journal      = {{IEEE} Trans. Dependable Secur. Comput.},
  volume       = {21},
  number       = {5},
  pages        = {4895--4906},
  year         = {2024},
  url          = {https://doi.org/10.1109/TDSC.2024.3363900},
  doi          = {10.1109/TDSC.2024.3363900},
  bibsource    = {dblp computer science bibliography, https://dblp.org}
}

@article{dagum1998openmp,
  title={OpenMP: an industry standard API for shared-memory programming},
  author={Dagum, Leonardo and Menon, Ramesh},
  journal={IEEE computational science and engineering},
  volume={5},
  number={1},
  pages={46--55},
  year={1998},
  publisher={IEEE}
}

@inproceedings{cheon2018bootstrapping,
  author    = {Jung Hee Cheon and Kyoohyung Han and Andrey Kim and Miran Kim and Yongsoo Song},
  title     = {Bootstrapping for Approximate Homomorphic Encryption},
  booktitle = {Advances in Cryptology--EUROCRYPT 2018: 37th Annual International Conference on the Theory and Applications of Cryptographic Techniques, Tel Aviv, Israel, April 29--May 3, 2018, Proceedings, Part I},
  pages     = {360--384},
  publisher = {Springer},
  year      = {2018}
}

@inproceedings{de2025encryptedllm,
  title={EncryptedLLM: Privacy-Preserving Large Language Model Inference via GPU-Accelerated Fully Homomorphic Encryption.},
  author={De Castro, Leo and Escudero, Daniel and Agrawal, Adya and Polychroniadou, Antigoni and Veloso, Manuela},
  booktitle={ICML},
  year={2025}
}

@article{zhang2024secure,
  title={Secure transformer inference made non-interactive},
  author={Zhang, Jiawen and Yang, Xinpeng and He, Lipeng and Chen, Kejia and Lu, Wen-jie and Wang, Yinghao and Hou, Xiaoyang and Liu, Jian and Ren, Kui and Yang, Xiaohu},
  journal={Cryptology ePrint Archive},
  year={2024}
}

@inproceedings{zhang2026moai,
  title={MOAI: Module-optimizing architecture for non-interactive secure transformer inference},
  author={Zhang, Linru and Wang, Xiangning and Sim, Jun Jie and Huang, Zhicong and Zhong, Jiahao and Wang, Huaxiong and Duan, Pu and Lam, Kwok Yan},
  booktitle={International Conference on Learning Representations},
  volume={2026},
  pages={27927--27953},
  year={2026}
}

@inproceedings{moon2025thor,
  title={THOR: Secure transformer inference with homomorphic encryption},
  author={Moon, Jungho and Yoo, Dongwoo and Jiang, Xiaoqian and Kim, Miran},
  booktitle={Proceedings of the 2025 ACM SIGSAC Conference on Computer and Communications Security},
  pages={3765--3779},
  year={2025}
}

@inproceedings{park2025powerformer,
  title={Powerformer: Efficient and high-accuracy privacy-preserving language model with homomorphic encryption},
  author={Park, Dongjin and Lee, Eunsang and Lee, Joon-Woo},
  booktitle={Proceedings of the 63rd Annual Meeting of the Association for Computational Linguistics (Volume 1: Long Papers)},
  pages={11090--11111},
  year={2025}
}

@article{zimerman2023converting,
  title={Converting transformers to polynomial form for secure inference over homomorphic encryption},
  author={Zimerman, Itamar and Baruch, Moran and Drucker, Nir and Ezov, Gilad and Soceanu, Omri and Wolf, Lior},
  journal={arXiv preprint arXiv:2311.08610},
  year={2023}
}

@article{zimerman2024power,
  title={Power-softmax: Towards secure llm inference over encrypted data},
  author={Zimerman, Itamar and Adir, Allon and Aharoni, Ehud and Avitan, Matan and Baruch, Moran and Drucker, Nir and Lerner, Jenny and Masalha, Ramy and Meiri, Reut and Soceanu, Omri},
  journal={arXiv preprint arXiv:2410.09457},
  year={2024}
}

@inproceedings{rovida2024transformer,
  title={Transformer-based language models and homomorphic encryption: An intersection with bert-tiny},
  author={Rovida, Lorenzo and Leporati, Alberto},
  booktitle={Proceedings of the 10th ACM International Workshop on Security and Privacy Analytics},
  pages={3--13},
  year={2024}
}

@article{lim2025tricycle,
  title={Tricycle: Private transformer inference with tricyclic encodings},
  author={Lim, Lawrence and Kalagi, Vikas and Agrawal, Divyakant and El Abbadi, Amr},
  journal={Cryptology ePrint Archive},
  year={2025}
}

@article{yang2025arion,
  title={ARION: Attention-optimized transformer inference on encrypted data},
  author={Yang, Linhan and Chen, Jingwei and Dai, Wangchen and Wang, Shuai and Wu, Wenyuan and Feng, Yong},
  journal={Cryptology ePrint Archive},
  year={2025}
}

@article{yu2026cachemir,
  title={Cachemir: Fully homomorphic encrypted inference of generative large language model with kv cache},
  author={Yu, Ye and Zhou, Yifan and Chen, Yi and Soto, Pedro and Xiong, Wenjie and Li, Meng},
  journal={arXiv preprint arXiv:2602.11470},
  year={2026}
}

@misc{park2026scalingfhebasedprivacypreservingml,
      title={Scaling up FHE-based Privacy-Preserving ML: Higher Throughput, Longer Inputs for LLama-3-8B}, 
      author={Jaiyoung Park and Sejin Park and Jai Hyun Park and Jung Ho Ahn and Jung Hee Cheon and Guillaume Hanrot and Jung Woo Kim and Minje Park and Damien Stehlé},
      year={2026},
      eprint={2601.18511},
      archivePrefix={arXiv},
      primaryClass={cs.CR},
      url={https://arxiv.org/abs/2601.18511}, 
}

@inproceedings{halevi2014algorithms,
  title={Algorithms in helib},
  author={Halevi, Shai and Shoup, Victor},
  booktitle={Annual Cryptology Conference},
  pages={554--571},
  year={2014},
  organization={Springer}
}

@article{halevi2021bootstrapping,
  title={Bootstrapping for helib},
  author={Halevi, Shai and Shoup, Victor},
  journal={Journal of Cryptology},
  volume={34},
  number={1},
  pages={7},
  year={2021},
  publisher={Springer}
}

@phdthesis{goldschmidt1964applications,
  title={Applications of division by convergence},
  author={Goldschmidt, Robert E},
  year={1964},
  school={Massachusetts Institute of Technology}
}

@article{qu2022improvements,
  title={Improvements of homomorphic evaluation of inverse square root},
  author={Qu, Hongyuan and Xu, Guangwu},
  journal={Available at SSRN 4258571},
  year={2022}
}

@inproceedings{lim2026hyperion,
  title={Hyperion: Private Token Sampling with Homomorphic Encryption},
  author={Lim, Lawrence and Liu, Jiaming and Kalagi, Vikas and Agrawal, Divyakant and El Abbadi, Amr},
  booktitle={Proceedings of the 64th Annual Meeting of the Association for Computational Linguistics (Volume 1: Long Papers)},
  pages={14150--14159},
  year={2026}
}

@inproceedings{kim2024privacy,
  title={Privacy-Preserving Embedding via Look-up Table Evaluation with Fully Homomorphic Encryption.},
  author={Kim, Jaeyun and Park, Saerom and Lee, Joohee and Cheon, Jung Hee},
  booktitle={ICML},
  pages={24437--24457},
  year={2024}
}

@inproceedings{avitan2025efficient,
  title={Efficient decoding methods for language models on encrypted data},
  author={Avitan, Matan and Baruch, Moran and Drucker, Nir and Zimerman, Itamar and Goldberg, Yoav},
  booktitle={Proceedings of the 14th International Joint Conference on Natural Language Processing and the 4th Conference of the Asia-Pacific Chapter of the Association for Computational Linguistics},
  pages={1777--1794},
  year={2025}
}

@article{rho2025traveling,
  title={Traveling Salesman-Based Token Ordering Improves Stability in Homomorphically Encrypted Language Models},
  author={Rho, Donghwan and Seo, Sieun and Sung, Hyewon and Min, Chohong and Ryu, Ernest K},
  journal={arXiv preprint arXiv:2510.12343},
  year={2025}
}

@inproceedings{pang2024bolt,
  title={Bolt: Privacy-preserving, accurate and efficient inference for transformers},
  author={Pang, Qi and Zhu, Jinhao and M{\"o}llering, Helen and Zheng, Wenting and Schneider, Thomas},
  booktitle={2024 IEEE Symposium on Security and Privacy (SP)},
  pages={4753--4771},
  year={2024},
  organization={IEEE}
}

@article{lu2023bumblebee,
  title={Bumblebee: Secure two-party inference framework for large transformers},
  author={Lu, Wen-jie and Huang, Zhicong and Gu, Zhen and Li, Jingyu and Liu, Jian and Hong, Cheng and Ren, Kui and Wei, Tao and Chen, WenGuang},
  journal={Cryptology ePrint Archive},
  year={2023}
}

@article{dong2023puma,

  title={Puma: Secure inference of llama-7b in five minutes},

  author={Dong, Ye and Lu, Wen-jie and Zheng, Yancheng and Wu, Haoqi and Zhao, Derun and Tan, Jin and Huang, Zhicong and Hong, Cheng and Wei, Tao and Chen, Wen-Guang and others},

  journal={Security and Safety},

  volume={4},

  pages={2025014},

  year={2025},

  publisher={EDP Sciences and CSPM}

}

@article{jha2025entropy,
  title={Entropy-Guided Attention for Private LLMs},
  author={Jha, Nandan Kumar and Reagen, Brandon},
  journal={arXiv preprint arXiv:2501.03489},
  year={2025}
}

@article{zeng2025mpcache,
  title={MPCache: MPC-Friendly KV Cache Eviction for Efficient Private Large Language Model Inference},
  author={Zeng, Wenxuan and Dong, Ye and Zhou, Jinjin and Ma, Junming and Tan, Jin and Wang, Runsheng and Li, Meng},
  journal={arXiv preprint arXiv:2501.06807},
  year={2025}
}

@article{zhang2025cipherprune,
  title={Cipherprune: Efficient and scalable private transformer inference},
  author={Zhang, Yancheng and Xue, Jiaqi and Zheng, Mengxin and Xie, Mimi and Zhang, Mingzhe and Jiang, Lei and Lou, Qian},
  journal={arXiv preprint arXiv:2502.16782},
  year={2025}
}

@inproceedings{xu2025breaking,
  title={Breaking the layer barrier: Remodeling private transformer inference with hybrid $\{$CKKS$\}$ and $\{$MPC$\}$},
  author={Xu, Tianshi and Lu, Wen-jie and Yu, Jiangrui and Chen, Yi and Lin, Chenqi and Wang, Runsheng and Li, Meng},
  booktitle={34th USENIX Security Symposium (USENIX Security 25)},
  pages={2653--2672},
  year={2025}
}

@inproceedings{chen2022x,
  title={THE-X: Privacy-Preserving Transformer Inference with Homomorphic Encryption},
  author={Chen, Tianyu and Bao, Hangbo and Huang, Shaohan and Dong, Li and Jiao, Binxing and Jiang, Daxin and Zhou, Haoyi and Li, Jianxin and Wei, Furu},
  booktitle={Findings of the Association for Computational Linguistics: ACL 2022},
  pages={3510--3520},
  year={2022}
}

@article{hou2026ciphergpt,
  title={Ciphergpt: Secure two-party gpt inference},
  author={Hou, Xiaoyang and Liu, Jian and Li, Jingyu and Li, Yuhan and Zhang, Jiawen and Lu, Wen-jie and Hong, Cheng and Ren, Kui},
  journal={IEEE Transactions on Dependable and Secure Computing},
  year={2026},
  publisher={IEEE}
}

@inproceedings{liang2024merge,
  title={Merge: Fast private text generation},
  author={Liang, Zi and Wang, Pinghui and Zhang, Ruofei and Xu, Nuo and Zhang, Shuo and Xing, Lifeng and Bai, Haitao and Zhou, Ziyang},
  booktitle={Proceedings of the AAAI Conference on Artificial Intelligence},
  volume={38},
  pages={19884--19892},
  year={2024}
}

@article{wu2024ditto,
  title={Ditto: Quantization-aware secure inference of transformers upon mpc},
  author={Wu, Haoqi and Fang, Wenjing and Zheng, Yancheng and Ma, Junming and Tan, Jin and Wang, Yinggui and Wang, Lei},
  journal={arXiv preprint arXiv:2405.05525},
  year={2024}
}

@article{rhoencryption,
  title={Encryption-friendly LLM architecture},
  author={Rho, Donghwan and Kim, Taeseong and Park, Minje and Kim, Jung Woo and Chae, Hyunsik and Ryu, Ernest K and Cheon, Jung Hee},
  journal={arXiv preprint arXiv:2410.02486},
  year={2024}
}

@article{hao2022iron,
  title={Iron: Private inference on transformers},
  author={Hao, Meng and Li, Hongwei and Chen, Hanxiao and Xing, Pengzhi and Xu, Guowen and Zhang, Tianwei},
  journal={Advances in neural information processing systems},
  volume={35},
  pages={15718--15731},
  year={2022}
}

@article{fan2023understanding,
  title={Understanding security in smart city domains from the ANT-centric perspective},
  author={Fan, Jiani and Yang, Wenzhuo and Liu, Ziyao and Kang, Jiawen and Niyato, Dusit and Lam, Kwok-Yan and Du, Hongyang},
  journal={IEEE Internet of Things Journal},
  year={2023},
  publisher={IEEE}
}

@article{lam2021ant,
  title={ANT-centric IoT security reference architecture—Security-by-design for satellite-enabled smart cities},
  author={Lam, Kwok-Yan and Mitra, Sananda and Gondesen, Florian and Yi, Xun},
  journal={IEEE Internet of Things Journal},
  volume={9},
  number={8},
  pages={5895--5908},
  year={2021},
  publisher={IEEE}
}
